\documentclass[11pt,a4paper]{article}
\usepackage[utf8]{inputenc}
\usepackage[T1]{fontenc}
\usepackage{lmodern} 
\usepackage{amsmath,amssymb,amsthm}
\usepackage[margin=2.6cm]{geometry}
\usepackage{enumitem}
\usepackage{tikz}
\usepackage{multirow}
\usepackage{hyperref}
\usepackage[ruled,vlined]{algorithm2e}

\newtheorem{theorem}{Theorem}
\newtheorem{lemma}{Lemma}
\newtheorem{fact}{Fact}

\newtheorem{corollary}{Corollary}
\newtheorem{proposition}{Proposition}
\newtheorem{definition}{Definition}
\theoremstyle{remark}
\newtheorem{remark}{Remark}

\newtheorem*{hallthm}{Hall's Theorem}

\newcommand{\w}{\operatorname{w}}
\newcommand{\N}{\mathbb{N}}

\title{Watching Systems on Interval Graphs: \\ A Quasi-Polynomial-Time Algorithm
}
\date{}

\author{Gennaro Cordasco, Luisa Gargano, Adele A. Rescigno \\
Department of Computer Science\\ University of Salerno, Italy
}

\def\lbl{L}
\def\bk{\mathbf{k}}
\newcommand{\remove}[1]{}
\def\ktot{\kappa}

\begin{document}
\maketitle

\begin{abstract}
Graph identification problems have received considerable attention because of their applications in several areas such as fault diagnosis, network monitoring, and system verification. One   fundamental concept in this field is that of  identifying codes, where  a selected subset of vertices  allows every vertex  to be uniquely distinguished through its closed neighborhood.
In this paper, we consider watching systems, a  generalization of  identifying codes that allows  any number of watchers to be placed at each selected vertex, each monitoring an arbitrary subset of
the  closed neighborhood  of the hosting vertex. The watching number $w(G)$ is the minimum
number of watchers needed to assign distinct nonempty labels to all
vertices. We give an exact dynamic programming algorithm for computing $w(G)$ on interval
graphs with $N$ vertices and maximum degree $\Delta$, running in time
$O(N\log N)\Delta^{O(\log\Delta)}$.
Consequently, the problem admits a
quasi-polynomial-time algorithm on interval graphs.
The same approach yields a polynomial-time
algorithm for interval graphs of bounded
clique number.
Moreover, when all intervals of a distinguished family,
called anchors, share a common point, we give  a monotone greedy algorithm running in
$O(N\log N)$ time.
Finally, we show that the quasi-polynomial bound implies that the associated
decision problem cannot be NP-hard under polynomial-time reductions
unless the Exponential Time Hypothesis fails, in contrast to the
NP-completeness of identifying codes on interval graphs.
\end{abstract}

\remove{

\begin{table}[t]
\centering
\small
\renewcommand{\arraystretch}{1.15}
\begin{tabular}{p{0.20\textwidth} p{0.72\textwidth}}
\hline
\textbf{Notation} & \textbf{Meaning} \\
\hline

$G=(V,E)$
& Input interval graph. \\

$N=|V|$
& Number of vertices of $G$. \\

$\Delta$
& Maximum degree of $G$. \\

$N[v]$
& Closed neighborhood of vertex $v$. \\

$a=(v,Z)$
& A watcher $a$ located at $v$, with watching zone $Z\subseteq N[v]$. \\

$W$
& A watching system, i.e., a set of watchers. \\

$L_W(v)$
& Label of vertex $v$, namely the set of watchers whose zones contain $v$. \\

$\w(G)$
& Watching number of $G$, i.e., the minimum cardinality of a watching system. \\


\hline
\end{tabular}
\caption{Basic notation for interval graphs and watching systems.}
\label{tab:notation-basic}
\end{table}
}

\section{Introduction}

Let $G=(V,E)$ be a graph. Given  a vertex $v\in V$, we denote by 
$N(v)=\{\,u\in V:(u,v)\in E\,\}$ its neighborhood and by
$N[v]=N(v)\cup\{v\}$  its closed neighborhood. The degree of $v$ is 
$d(v)=|N(v)|$,  and the maximum degree of $G$ is
$\Delta=\max_{v\in V} d(v).$

An identifying code is a subset  of vertices $C\subseteq V$ such that the sets
$N[v]\cap C$,  for $v\in V,$
are all nonempty and pairwise distinct. Thus each  vertex is dominated by the
code $C$ and can be uniquely identified by the code vertices that are contained in its closed neighborhood~\cite{KCL98}.


\medskip

\emph{Watching systems} were introduced in~\cite{ACHL}
to generalize this model by allowing greater flexibility
in the monitored sets. A watcher is located at a
vertex $v$ and is assigned an arbitrary watching zone
$Z\subseteq N[v],$
rather than being forced to monitor the whole closed neighborhood $N[v]$.
Moreover, several watchers may be located at the same vertex. As for identifying codes, the watchers must induce nonempty and pairwise
distinct labels on the vertices. We now give the formal definition in the setting considered in this paper.

\medskip

\begin{definition}\label{WS}
A \emph{watcher} is a pair $a=(v,Z)$, where $v\in V$ is its
\emph{location} and $Z\subseteq N[v]$ is its \emph{zone}. 
\\
A \emph{watching system} is a finite set $W$ of watchers such that, for every
vertex $v\in V$, the label
\[
L_W(v)=\{\,a\in W\, :\, a=(u,Z),\ v\in Z\,\}
\]
is nonempty and the labels are pairwise distinct. The \emph{watching number}
$\w(G)$ is the minimum cardinality of a watching system for $G$.
\end{definition}
This additional flexibility ensures that every
graph admits a watching system and may substantially
reduce the number of required monitoring devices \cite{ACHL}.

Notice that in every optimal watching system $W$,
the zones of the watchers are nonempty and pairwise
distinct, that is, $Z\neq\emptyset$ for every watcher
$a=(v,Z)\in W$ and $Z\neq Z'$ for any two distinct
watchers $a=(v,Z),\,a'=(v',Z')\in W$.
Indeed, a watcher whose zone is either empty
or coincides with the zone of another watcher
can be removed without affecting the nonemptiness
and pairwise distinctness of the labels.

\subsection*{Related Work}
The decision version of the identifying code problem,
introduced in~\cite{KCL98}, is NP-complete, and various bounds
and polynomial-time algorithms for restricted
graph classes are known.
We refer to~\cite{L} for a comprehensive
bibliography on identifying codes and related
identification models.

Watching systems were  introduced by Auger et
al. in \cite{ACHL}. 
Since their introduction, structural properties
and extremal bounds for watching systems  on various graph classes, including
grids and Kneser graphs, have been obtained \cite{AH13,ACHL14,RM17,Ghorbani20,
Ghorbani21}.
\\
Recently, a constrained variant of watching systems
in which at most $\beta$ watchers may be located
at the same vertex has been considered
in~\cite{ws-bound}.
The authors show how restrictions on watcher
multiplicity can affect both the computational
complexity of the problem and the design of algorithms.

Identification problems on interval graphs
have received particular attention in the literature. In particular,
Foucaud \textit{et
al.} \cite{FMNPV17} investigated identifying
codes 
on interval graphs,
and showed that the problem remains
NP-hard even when restricted to this graph class.
A 6-approximation
algorithm for identifying codes on interval
graphs has  been given  in \cite{BLLPT15}.
\\
The first algorithmic results for watching systems on general interval graphs were obtained in~\cite{berlin}, where  a polynomial-time $2$-approximation algorithm was developed.
The proposed algorithm exploits an ordering of the intervals and a greedy assignment of identifying signatures. NP-hardness of the Watching System problem on chordal and bipartite graphs was also established. However, the existence of an exact polynomial-time algorithm for watching systems on interval graphs was left   open.

\subsection*{Our Contribution}
In this paper, given an interval representation of
a graph with $N$ vertices and maximum degree $\Delta$,
we provide an exact algorithm for computing its
watching number in time
$O(N\log N)\Delta^{O(\log\Delta)}$.
The algorithm is presented in Section~\ref{sec-quasi}.
The same approach yields a polynomial-time algorithm
for interval graphs of bounded clique number.

As a consequence of the quasi-polynomial running
time, we obtain that the problem cannot be NP-hard
under polynomial-time reductions unless the
Exponential Time Hypothesis (ETH) fails.
This establishes a conditional complexity separation
from classical identifying codes, whose decision
problem is NP-complete on interval graphs.

In Section~\ref{sec:oneclique}, we consider the
special case in which all anchors (defined in
Section~\ref{sec:background}) share a common point;
we show that the watching number can be computed
in $O(N\log N)$ time.

\begin{table}[t]
\centering
\small
\renewcommand{\arraystretch}{1.15}
\begin{tabular}{p{0.20\textwidth} p{0.72\textwidth}}
\hline
\textbf{Notation} & \textbf{Meaning} \\
\hline

$\rho(v)$
& Rightmost inclusion-maximal interval intersecting $v$. \\


$I_1,\ldots,I_n$
& Anchors. \\

$l(v),r(v)$
& Leftmost and rightmost anchor indices in the support of $v$ (i.e., $[l(v),r(v)]$ is the interval of indices $j$ such that $I_j\in N[v]$). \\

$B_t$
& Batch of vertices whose support ends at $I_t$:
$\displaystyle B_t=\{\,v\in V:r(v)=t\,\}$. \\

$\bk=(k_1,\ldots,k_n)$
& Multiplicity vector specifying the available
number of watchers at each anchor. \\

$\mathcal W_{\bk}$
& Set of distinguishable watchers whose locations
are fixed according to $\bk$ and whose zones are
yet to be assigned. \\

$k_t$
& Number of available watchers at anchor $I_t$. \\

$\lbl$
& A nonempty subset of $\mathcal W_{\bk}$,
i.e., a possible label. \\

$s(\lbl)$
& Start of $\lbl$: the smallest anchor index carrying a watcher of $\lbl$. \\

$e(\lbl)$
& End of $\lbl$: the largest anchor index carrying a watcher of $\lbl$. \\

$C(s,t,\bk)$
& Number of nonempty labels $\lbl$ satisfying
$s(\lbl)=s$ and $e(\lbl)=t$, for multiplicity vector $\bk$. \\

$\lambda_t$
& Smallest left support endpoint among vertices having $r(v)>t$:
$\displaystyle
\lambda_t=\min\{\,l(v):r(v)>t\,\}$ for $t<n$, and
$\lambda_n=+\infty$. \\

$[\lambda_t,t]$
& Active window after processing batch $B_t$. \\

$\displaystyle
\beta=4\left\lceil\log_2(\Delta+2)\right\rceil$ 
& Upper bound on the number of watchers in a support
or active window of an optimal watching system. \\

$P$
& Current pool of unused labels available during the sweep. \\

$P_s$
& Labels of the pool having start $s$:
$\displaystyle
P_s=\{\,\lbl\in P:s(\lbl)=s\,\}$. \\
\hline
\end{tabular}
\caption{Notation for anchors, supports, and labels.}
\label{tab:notation-basic2}
\end{table}

\section{Preliminary results} \label{sec:background}

Let $G=(V,E)$ be an interval graph with $N=|V|$
vertices, and assume that an interval representation
of $G$ is given.
We identify the vertices of $G$ with the closed
intervals of this representation. 
The inclusion-maximal intervals of the representation are ordered from left
to right by nondecreasing left endpoint, breaking ties arbitrarily among
identical intervals. Their right endpoints are nondecreasing in the same
order.  Moreover, for every vertex $v$, the inclusion-maximal intervals intersecting $v$ form a consecutive block in this order.

If $\Delta\leq 1$, then $G$  consists of isolated vertices and/or a matching and  $\w(G)=N$.
Henceforth, we assume $\Delta\geq 2$.

For every vertex $v$, let $\rho(v)$ denote the rightmost inclusion-maximal
interval intersecting $v$. An inclusion-maximal interval is called an
\emph{anchor} if it equals $\rho(v)$ for some vertex $v$.

We denote by
$
I_1,\ldots,I_n
$ 
the anchors, ordered from left to right. Throughout the paper, we use $[m]=\{1,\ldots,m\}$
for every nonnegative integer $m$, with
$[0]=\emptyset$, and denote by $\N_0$
the set of nonnegative integers.

\begin{lemma}\label{lem:norm}
There exists an optimal watching system in which every watcher is located at
one of the anchors $I_1,\ldots,I_n$.
\end{lemma}

\begin{proof}

Let $W$ be an optimal watching system and
let $a=(v,Z_a)\in W$.
Choose an inclusion-maximal interval $u$
containing $v$. Then $N[v]\subseteq N[u]$. Since $Z_a\subseteq N[v]$, we also have
$Z_a\subseteq N[u]$, and therefore $(v,Z_a)$ can be replaced by $(u,Z_a)$.

Suppose that $u$ is not an anchor, and let $u^+$ be the next
inclusion-maximal interval to the right of $u$. Such an interval exists, because the rightmost inclusion-maximal interval is an anchor.

We claim that $
N[u]\subseteq N[u^+].
$
Indeed, let $x\in N[u]$. Since $u$ is not an anchor, we have
$\rho(x)\neq u.$
Because $u$ intersects $x$ and $\rho(x)\neq u$, the interval $\rho(x)$ lies strictly to the right of $u$.
The inclusion-maximal intervals intersecting $x$ form a consecutive block, so the next one, $u^+$, also intersects $x$. Hence $x\in N[u^+].$

Thus a watcher located at $u$ can be shifted to $u^+$ while keeping its zone
unchanged and preserving the watching system. The  iteration of  this operation  eventually moves the watcher to an
anchor. Applying the argument to every watcher yields an optimal watching
system in which every watcher is located at one of the anchors
$I_1,\ldots,I_n$.
\end{proof}

By Lemma~\ref{lem:norm}, from now on we restrict our attention to watching systems whose watchers are located at anchors. Therefore, we can describe the   locations of the watchers  by a multiplicity vector indexed on the anchors
\[
\bk=(k_1,\ldots,k_n)\in\N_0^n,
\]
where $k_t$ is the number of watchers located at $I_t$.


\begin{definition}\label{feasib}
A vector $\bk=(k_1,\ldots,k_n)\in\N_0^n$
is called a \emph{feasible multiplicity vector}
if there exists a watching system whose watchers
are located at anchors, with at most $k_t$
watchers located at $I_t$, for $t=1,\ldots,n$.
\end{definition}

\medskip

For any vertex $v$, the set of the indices of anchors in the
closed neighborhood of $v$
$
\{\,j\in[n]: I_j\in N[v]\,\}
$,
is a nonempty integer interval $[l(v),r(v)]$,
called the \emph{support} of $v$.

\begin{lemma}\label{lem:supports}
If $v=[x,y]$ and $j\in [l(v),r(v)]$ is an index in the support of $v$, then $I_j$ contains at least one of $x$ and $y$.
\end{lemma}

\begin{proof}
Since $\rho(v)$ is an anchor intersecting $v$,
the support of $v$ is nonempty.
The anchors $I_1,\ldots,I_n$ form an ordered subset of the
inclusion-maximal intervals. Since the inclusion-maximal intervals
intersecting $v$ form a consecutive block in their left-to-right order, also the
anchors intersecting $v$ form a consecutive subsequence of
$I_1,\ldots,I_n$. Therefore, we get that 
$
\{\,j\in[n]:I_j\in N[v]\,\}=[l(v),r(v)]
$
for suitable indices $l(v)\le r(v)$.

Now let
\[
v=[x,y]
\qquad\text{and}\qquad
I_j=[a_j,b_j]\in N[v].
\]
Suppose that $I_j$ contains neither $x$ nor $y$. Since $I_j$ intersects $v$,
we would have
$
x<a_j\le b_j<y
$. 
Therefore, we get that $I_j$ is contained in $v$.
In turn,  $v$ is contained in some inclusion-maximal interval. Therefore, we
obtain that $I_j$ is
strictly contained in another maximal interval, contradicting the maximality
of $I_j$. Hence $I_j$ contains at least one endpoint of $v$.
\end{proof}

For each $t\in[n]$, let $B_t=\{\,v\in V:r(v)=t\,\}$ be the set of intervals whose support ends at  $I_t$.

\begin{remark}\label{rem:nonempty-batches}
$B_t\neq\emptyset$, for  $t=1,\ldots,n$.
Indeed, since $I_t$ is an anchor, by definition there exists a vertex $v$ such that $\rho(v)=I_t.$
Thus $I_t$ is the rightmost inclusion-maximal interval intersecting $v$.
In particular, $I_t$ is the rightmost anchor intersecting $v$, and therefore $r(v)=t.$
Hence $v\in B_t$.
\end{remark}

\medskip 

Given a multiplicity vector $\bk$, let
$\mathcal W_{\bk}$ be a set of distinguishable
watchers, with $k_t$ watchers located at anchor
$I_t$, for $t=1,\ldots,n$, whose zones are yet
to be assigned.

For a nonempty set $\lbl\subseteq\mathcal W_{\bk}$,
let $s(\lbl)$ and $e(\lbl)$, called the
\emph{start} and \emph{end} of $\lbl$, respectively,
be the smallest and largest indices of anchors
carrying a watcher of $\lbl$.

For anchor indices $s$ and $t$ with $s\le t$,
define $C(s,t,\bk)$ as the number of nonempty
subsets $\lbl$ of $\mathcal W_{\bk}$ satisfying
$s(\lbl)=s$ and $e(\lbl)=t$.



\begin{lemma}\label{lem:numlabels}
The number of labels with start $s$ and end $t$ is 
$$C(s,t,\bk)=\begin{cases}
    2^{k_s} - 1 & \mbox{ if } s=t; \\
    (2^{k_s} - 1)(2^{k_t} - 1) 2^{\sum_{j=s+1}^{t-1}k_j} & \mbox{ if } s<t.
\end{cases}
$$
\end{lemma}
\begin{proof}
If $s=t$, then $\lbl$ can be chosen among the $2^{k_s}-1$    nonempty subsets of the
$k_s$ watchers located at $I_s$.

Assume now that $s<t$. In order to have $s(\lbl)=s$ and $e(\lbl)=t$, the set $\lbl$
must contain at least one watcher located at $I_s$ and one
located at $I_t$. Hence, there are respectively $2^{k_s}-1$ and
$2^{k_t}-1$ choices. Moreover, every watcher located at an
intermediate anchor $I_{s+1},\ldots,I_{t-1}$ may be chosen independently,
giving $
2^{\sum_{j=s+1}^{t-1}k_j}
$
possibilities. Finally,  no watcher outside the interval of anchors $[s,t]$ can
belong to $\lbl$. Therefore, the number of possible  labels is
$
(2^{k_s}-1)(2^{k_t}-1)
2^{\sum_{j=s+1}^{t-1}k_j}.$
\end{proof}

\begin{lemma}\label{lem:matching}
Given a vector $\bk=(k_1,\ldots,k_n)\in\N_0^n$,
the following properties are equivalent:
\begin{itemize}
    \item[i)] $\bk$ is feasible;
    \item[ii)] there exists a one-to-one mapping
    $f$ between $V$ and a subset of
    $2^{\mathcal W_{\bk}}\setminus\{\emptyset\}$
    such that
    \[
    l(v)\le s(f(v)) \quad\text{and}\quad
    e(f(v))\le r(v),\quad\text{for all }v\in V.
    \]
\end{itemize}
\end{lemma}


\begin{proof}
Assume that $\bk$ is feasible and let $W$ be
a watching system having at most $k_t$ watchers
located at anchor $I_t$, for $t=1,\ldots,n$.
Denote by $\lbl_W(v)$ the label assigned to
vertex $v$.
We can identify each watcher of $W$ with a distinct
watcher of $\mathcal W_{\bk}$ located at the same
anchor.

By Lemma~\ref{lem:supports}, the anchors belonging
to $N[v]$ are
\[
I_{l(v)},I_{l(v)+1},\ldots,I_{r(v)}.
\]
Hence, a nonempty set of watchers
$\lbl\subseteq\mathcal W_{\bk}$ can be assigned as the label of $v$ if and only if
\[
l(v)\le s(\lbl)
\quad\text{and}\quad
e(\lbl)\le r(v).
\]
Recalling that the labels of $W$ are nonempty
and pairwise distinct, we get the desired
mapping  $f(v)=\lbl_W(v)$.

Conversely, suppose that the mapping $f$ is given.
For each watcher $a\in\mathcal W_{\bk}$, define
\[
Z_a=\{\,v\in V:a\in f(v)\,\}.
\]
If $a$ is located at $I_t$, then for every
$v\in Z_a$ we have
\[
l(v)\le t\le r(v).
\]
This implies that $I_t\in N[v]$, or equivalently
$v\in N[I_t]$, which in turn gives
$Z_a\subseteq N[I_t]$.
Hence, $Z_a$ is a valid zone for $a$.

By construction, the labels induced by these
watchers are nonempty and pairwise distinct.
Therefore,
\[
W=\{\,(I_t,Z_a): a\in\mathcal W_{\bk}
       \text{ is located at } I_t\,\}
\]
is a watching system having at most $k_t$
watchers located at anchor $I_t$, for
$t=1,\ldots,n$.
Hence, $\bk$ is feasible.
\end{proof}

By Lemma~\ref{lem:norm} and the definition of
a feasible multiplicity vector, we immediately
obtain the following result.

\begin{corollary}\label{cor-feasability}
    $\w(G)=\min\left\{
\sum_{t=1}^n k_t:
\bk\text{ is feasible}
\right\}.$
\end{corollary}

We now bound the total number of watchers located
at intervals sharing a common point.
\begin{lemma}\label{lem:compression}
In every optimal watching system and for every point $p$ of the line, at most
\[
2\left\lceil\log_2(\Delta+2)\right\rceil
\]
watchers are located at intervals containing $p$.
\end{lemma}

\begin{proof}
Consider  an optimal watching system  $W$ and let $p$ be a point on the line.
Define
$$
W_p=\{\,a\in W:\ p \text{ is contained in the location of }a\,\},
\mbox{ and }
U=\bigcup_{a\in W_p} Z_a.
$$
The set $U$ contains the  vertices whose label  includes at least one watcher of $W_p$.

If $|W_p|\le 2\left\lceil\log_2(\Delta+2)\right\rceil,
$ there is nothing to prove. Hence, we  assume that
$|W_p|>2\left\lceil\log_2(\Delta+2)\right\rceil.
$

Among the locations of the watchers in $W_p$, let $I_l$ be one with the
smallest left endpoint and let $I_r$ be one with the largest right endpoint.\\
Every vertex $x\in U$ belongs to $N[I_l]$ or to $N[I_r]$.
Indeed, $x$ belongs to the zone of some watcher of $W_p$, whose location is
an interval $[a,b]$ containing $p$: If $x$ contains $p$, then it intersects
both $I_l$ and $I_r$. If $x$ lies to the left of $p$, then it intersects
$I_l$; symmetrically, if $x$ lies to the right of $p$, then it intersects
$I_r$.

Let
$
U_l=U\cap N[I_l] \text{ and } U_r=U\setminus U_l.
$
Then $U_r\subseteq N[I_r]$.

Place $\left\lceil\log_2(|U_l|+1)\right\rceil$ 
new watchers at $I_l$. Their zones can be chosen as subsets of $U_l$
so that the vertices of $U_l$ receive pairwise
distinct nonempty labels involving these new watchers.
Similarly, place
$\left\lceil\log_2(|U_r|+1)\right\rceil$
new watchers at $I_r$, with zones contained in $U_r$
and chosen so that the vertices of $U_r$ receive
pairwise distinct nonempty labels involving these
watchers.

Replace all watchers in $W_p$ by these new watchers. Vertices outside $U$
are unaffected, since no watcher of $W_p$ was in  their labels.
Vertices in $U_l$ receive pairwise distinct nonempty labels using watchers
located at $I_l$, while vertices in $U_r$ receive pairwise distinct nonempty
labels using watchers located at $I_r$. Since the two sets of new watchers
are disjoint, a vertex of $U_l$ and a vertex of $U_r$ also receive distinct
labels.
Moreover, every vertex in $U$ is distinguished
from every vertex outside $U$ by at least one
of the new watchers. Hence the resulting set is again a watching system.

Noticing that 
$|U_l|\le |N[I_l]|\le \Delta+1 \text{ and } |U_r|\le |N[I_r]|\le \Delta+1,$
the total number of new watchers is at most $2\left\lceil\log_2(\Delta+2)\right\rceil.$
Thus the watchers of $W_p$ can be replaced by fewer watchers, yielding a
watching system smaller than $W$, contradicting the optimality of $W$.
\end{proof}

Let $\beta=4\left\lceil\log_2(\Delta+2)\right\rceil.$
For $t=1,\ldots,n-1$, let
$
\lambda_t=\min\{\,l(v):r(v)>t\,\}, 
$
be the smallest left support endpoint among vertices having $r(v)>t$ and set $\lambda_n=+\infty$.

The anchors with indices in $[\lambda_t,t]$
form the \emph{active window} after processing
batch $B_t$.
The active window is empty whenever $\lambda_t>t$;
in particular, it is empty after processing $B_n$.

\begin{lemma}\label{lem:window}
In every optimal watching system whose watchers
are located at anchors,
\begin{equation}\label{lemma8-1}
\sum_{j=l(v)}^{r(v)} k_j\le\beta
\qquad\text{for every }v\in V.
\end{equation}
Moreover, for every $t=1,\ldots,n-1$,
\begin{equation}\label{lemma8-2}
\sum_{j=\lambda_t}^{t} k_j\le\beta.
\end{equation}
\end{lemma}
\begin{proof}
By Lemma~\ref{lem:supports}, every anchor in the support of a vertex $v$
contains at least one endpoint of $v$. By Lemma~\ref{lem:compression}, at most
$
2\left\lceil\log_2(\Delta+2)\right\rceil
$
watchers can be located at anchors containing each endpoint of $v$.
Therefore,
\[
\sum_{j=l(v)}^{r(v)} k_j
\le
4\left\lceil\log_2(\Delta+2)\right\rceil
=
\beta.
\]

Now fix $t\in\{1,\ldots,n-1\}$. Since every anchor yields a nonempty batch,
$B_{t+1}\neq\emptyset$. Hence there exists at least one vertex $v$ with
$r(v)>t$, so $\lambda_t$ is well defined.
\\
By the definition of $\lambda_t$, there exists a vertex $v$ such that
$
l(v)=\lambda_t
\text{ and }
r(v)>t.$
Hence
$
[\lambda_t,t]\subseteq[l(v),r(v)]
$
and
\[
\sum_{j=\lambda_t}^{t} k_j
\le
\sum_{j=l(v)}^{r(v)} k_j
\le
\beta.
\]
\end{proof}

\section{The  algorithm }\label{sec-quasi}
The algorithm considers  the anchors from left to right. At step $t$, it
processes the batch
\begin{equation}\label{Bt}
B_t=\{\,v\in V \, :r(v)=t\,\},
\end{equation}
that is, the set of   all the vertices whose support ends at $I_t$. 

At each step, we denote by $P$ the pool of  available labels (according to the current multiplicities). When processing $B_t$, the end condition of Lemma~\ref{lem:matching} is always satisfied for every label currently in the pool. Therefore,  whether a label can be used depends only on its start value. This implies that one can process each batch using a greedy strategy. The choice is done by giving preference  to labels with smaller start values in order to preserve  labels that can be used for future batches.

The dynamic program combines the greedy procedure with the choice of the multiplicities $k_t$. By Lemma~\ref{lem:window}, in an optimal normalized
watching system, the number of watchers located
in the active window $[\lambda_t,t]$ is bounded
by $\beta$. Hence, a state needs to retain information only about watcher locations in this window and about the numbers of available labels associated with them.
At each transition, the algorithm chooses the multiplicity at the next anchor $I_t$, introduces the newly available labels, processes the next batch greedily, and removes information that can no longer affect future vertices.
The next subsection establishes some  properties used for this approach; the dynamic program is then described formally in Section~\ref{sec:DPalgorithm}.

\subsection{Preliminary properties}

Fix a multiplicity vector $\bk$.
For each $t\in[n]$, let
$B_t$ be
 as defined in \eqref{Bt}.
Recall that, before processing $B_t$, $P$ denotes the current pool of retained
unused labels, each satisfying
$
e(\lbl)\le t.
$

Let now  $v$ be any vertex with $r(v)\ge t$. By Lemma~\ref{lem:matching},  vertex $v$ can use a label
$\lbl\in P$ if and only if
$l(v)\le s(\lbl) \text{ and } e(\lbl)\le r(v).$ 
Since
$e(\lbl)\le t\le r(v),$
the second condition is always true. Hence $v$ can use $\lbl$  if and only if
$l(v)\le s(\lbl).$

Hence labels in the pool having the same start value are interchangeable for
all vertices that remain to be processed. For each start value $s$, define the corresponding start class by
$
P_s=\{\,\lbl\in P:s(\lbl)=s\,\}.
$
Thus $P_s$ is the set of labels in the current pool whose start value is $s$.
For every integer $l$, define
\[
A_P(l)=|\{\,\lbl\in P:s(\lbl)\ge l\,\}|.
\]

\begin{table}[t]
\centering
\small
\renewcommand{\arraystretch}{1.15}
\begin{tabular}{p{0.20\textwidth} p{0.72\textwidth}}
\hline
\textbf{Notation} & \textbf{Meaning} \\
\hline
$A_P(l)$
& Number of labels in $P$ whose start is at least $l$:
$\displaystyle
|\{\,\lbl\in P:s(\lbl)\ge l\,\}|$. \\

$L_t$
& Set of labels selected by the greedy batch procedure for batch $B_t$. \\

$\sigma_1<\cdots<\sigma_q$
& Distinct start values of the label classes under consideration. \\

$a_i$
& Number of vertices in the current batch that can use a label starting at
$\sigma_i$. \\

$x_i$
& Number of labels selected from class $P_{\sigma_i}$. \\

$X_i$
& Cumulative number of selected labels:
$\displaystyle X_i=x_1+\cdots+x_i$. \\

$c(s)$
& Truncated number of currently available labels having start $s$:
$\displaystyle
\min\{|P_s|,\Delta+1\}$. \\

\hline
\end{tabular}
\caption{Notation used in the greedy batch procedure
and the feasibility algorithm.}
\label{tab:notation-basic3}
\end{table}

We say that the batch $B_t$ is \emph{saturated}
by a set $P$ of labels if its vertices can be
mapped to pairwise distinct labels of $P$
satisfying the conditions of
Lemma~\ref{lem:matching}.

\begin{definition}\label{def:batch-quantities}
Whenever $P\neq\emptyset$,
let $\sigma_1<\sigma_2<\cdots<\sigma_q$
be the  start values of the labels  in $P$ before processing $B_t$. The nonempty start classes are therefore
$
P_{\sigma_1},\ldots,P_{\sigma_q}.
$
For each \(i\in[q]\), define
\begin{equation}\label{l1}
    c_i
=
|P_{\sigma_i}|
=
|\{\,\lbl\in P:s(\lbl)=\sigma_i\,\}|
\end{equation}
and
\begin{equation}\label{l2}
a_i
=
|\{\,v\in B_t:l(v)\le \sigma_i\,\}|.
\end{equation}
Moreover, for every subset \(R\subseteq P\), define
\begin{equation}\label{l3}
z_i(R)
=
|\{\,\lbl\in R:s(\lbl)\le \sigma_i\,\}|.
\end{equation}
If $P=\emptyset$, we set $q=0$.
\end{definition}

We shall  greedily process each batch $B_t$.

\medskip

\noindent \textbf{Greedy batch procedure.} Let $t\in[n]$, and let $P$ be the current pool before processing the batch $B_t$.
Starting from the empty set, the \emph{greedy batch procedure} considers the labels of $P$ according to the 
nondecreasing order of their start value. Each considered label is added to the 
 already  selected labels if the resulting set of labels admits a one-to-one mapping with a subset of  $B_t$.

Formally, the greedy batch procedure processes the start classes
$
P_{\sigma_1},P_{\sigma_2},\ldots,P_{\sigma_q}
$
in this order.
It maintains a set $L_t$ of selected labels, initially $L_t=\emptyset$. For each class $P_{\sigma_i}$, the procedure repeatedly adds arbitrary labels from $P_{\sigma_i}$ to $L_t$ as long as the enlarged set can still be assigned injectively to vertices of $B_t$.
When it is not possible to add a label from $P_{\sigma_i}$  without destroying assignability, the procedure  proceeds to the next class $P_{\sigma_{i+1}}$.
The procedure stops as soon as either $|L_t|=|B_t|$ or all start classes have been processed.
If it stops with $|L_t|=|B_t|$, then $L_t$ saturates $B_t$; otherwise, the procedure fails to saturate the batch.

\medskip

In the following, we  use Hall's theorem in its standard bipartite-graph formulation.
\begin{hallthm}{\cite{Hall}}  A  bipartite graph $H=(X\cup Y,E)$,  with parts  $ X$ and $Y$,  has a matching saturating
all vertices of $X$ if and only if
$|N_H(S)|\ge |S|$, for any $S\subseteq X.$
\end{hallthm}

\begin{lemma}\label{lem:dominance}
Fix $t\in[n]$.
\begin{enumerate}[label=(\roman*)]

\item Consider two pools  $P'$ and $P''$  of  labels that are unused before processing $B_t$. If
$A_{P'}(l)\ge A_{P''}(l)$  for every  $l,$
then any feasible assignment of distinct labels from $P''$ to   a subset of the vertices 
$v$ with $r(v)\ge t$ can be replaced by a feasible assignment of labels
from $P'$.

\item
Let $P$ be the pool before processing $B_t$, and suppose that it is
possible to assign a distinct label from $P$ to each vertex in $B_t$.

Then the  set  of labels $L_t\subseteq P$   selected by {\em greedy batch procedure} admits a one-to-one mapping with    $B_t$.
Moreover, for every other set
$X\subseteq P$ admitting a  one-to-one mapping with    $B_t$, it holds
\[
|\{\,\lbl\in L_t:s(\lbl)\ge l\,\}|
\le
|\{\,\lbl\in X:s(\lbl)\ge l\,\}|
\qquad\text{for every }l.
\]
\end{enumerate}
\end{lemma}

\begin{proof}

\noindent\textbf{(i)}
Define a bipartite graph $H$ whose parts are
disjoint copies of $P'$ and $P''$, where the label
$\lbl'\in P'$ is adjacent to the label
$\lbl''\in P''$ whenever
$s(\lbl')\ge s(\lbl'')$.
We show that $H$ admits a matching saturating $P''$.

Let $Y\subseteq P''$ be nonempty and  set $
\ell=\min\{s(\lbl):\lbl\in Y\}.
$
We have that the neighborhood of $Y$ corresponds to the set of  labels $\lbl'\in P'$ satisfying
$
s(\lbl')\ge \ell.
$
Hence
$
|N_H(Y)|=A_{P'}(\ell).
$
By hypothesis, we know that 
$
A_{P'}(\ell)\ge A_{P''}(\ell).
$
Moreover, every label of $Y$ has start at least $\ell$. Therefore, we get 
$
A_{P''}(\ell)\ge |Y|.
$
\\
As a consequence, we have that 
$
|N_H(Y)|\ge |Y|.
$
Therefore,  Hall's condition holds
for every subset of $P''$. We can then  apply
 Hall's theorem  and we get that there exists a matching saturating $P''$. 
 Equivalently,
there is an injective mapping
$
\varphi:P''\to P'
$
such that
$
s(\varphi(\lbl))\ge s(\lbl)
\text{ for every }\lbl\in P''.
$

\smallskip
Now let $v$ be a vertex with $r(v)\ge t$ and suppose that $v$ can use a label
$\lbl\in P''$. Since $\lbl$ belongs to the current pool,
$
e(\lbl)\le t\le r(v).$
Hence, by Lemma~\ref{lem:matching}, usability is determined by
$l(v)\le s(\lbl).$
Since
$
s(\varphi(\lbl))\ge s(\lbl),
$
we also have
$
l(v)\le s(\varphi(\lbl)).
$
Moreover, since $\varphi(\lbl)\in P'$, we have
$
e(\varphi(\lbl))\le t\le r(v).
$
\\
Thus $v$ can use $\varphi(\lbl)$ as well. We then replace every used label $\lbl$ by
the label $\varphi(\lbl)$ and still get a feasible assignment using labels in $P'$.

\medskip
\noindent\textbf{(ii)}
Every vertex $v\in B_t$ satisfies $r(v)=t$, while every label
$\lbl\in P$ satisfies $e(\lbl)\le t$. Hence, by Lemma~\ref{lem:matching},
$v\in B_t$ can use $\lbl\in P$ if and only if $l(v)\le s(\lbl).$

Consider now the bipartite graph $H=(P\cup B_t, E)$  where
a label $L\in P$ is adjacent to a vertex $v\in B_t$ if and only if
$
l(v)\le s(L).
$
Thus, the neighborhood of a label $L$ is
$$
N_H(L)=\{\,v\in B_t:l(v)\le s(L)\,\}.
$$
For each \(i\in[q]\), let
$
N_i=\{\,v\in B_t:l(v)\le \sigma_i\,\}
$ be the neighborhood of $P_{\sigma_i}$ in $H$. By definition,
$|N_i|=a_i.$
Since $
\sigma_1<\sigma_2<\cdots<\sigma_q,
$ the neighborhoods of the start classes $P_{\sigma_1}, P_{\sigma_2},\ldots, P_{\sigma_q}$
are nested (i.e., $
N_1\subseteq N_2\subseteq\cdots\subseteq N_q.
$). Hence Hall's theorem gives the following prefix characterization:
\begin{equation}\label{eq:prefix-matchability}
R\subseteq P \text{ admits an injective mapping to  } B_t
\quad\Longleftrightarrow\quad
z_i(R)\le a_i
\text{ for every }i\in[q].
\end{equation}
Indeed, for necessity, consider the labels of \(R\) whose start is at most
\(\sigma_i\). All of them have their neighborhood contained in \(N_i\), so
Hall's condition implies
$
z_i(R)\le |N_i|=a_i.
$
Conversely, let \(Y\subseteq R\) be nonempty; we are going to show that $
|N_H(Y)|\ge |Y|.
$ Let \(\sigma_i\) be the
largest start value among the labels of \(Y\). Since the neighborhoods are
nested, the neighborhood of \(Y\) is exactly \(N_i\). Moreover,
\[
|Y|\le z_i(R)\le a_i=|N_i|.
\]
Thus Hall's condition holds for every \(Y\subseteq R\), proving
\eqref{eq:prefix-matchability}.
The \emph{greedy batch procedure} processes the classes
$
P_{\sigma_1},\ldots,P_{\sigma_q}
$
in this order. Denote by $g_i$  the number of labels selected after the first
\(i\) classes have been processed. By
\eqref{eq:prefix-matchability}, we have that
after processing the first \(i-1\) classes,  the maximum number of
labels that can be selected is \(g_{i-1}\). 
 When the next class is considered, 
at most \(c_i\) additional labels become  available from
\(P_{\sigma_i}\). 
Moreover,  the
prefix condition imposes the upper bound \(a_i\) on $g_i$. Therefore, we get the following
recurrence:
$g_0=0$ and 
\[
g_i=\min\{\,g_{i-1}+c_i,\;a_i\,\}.
\]
Summarizing,  \(g_i\) is  the maximum number of labels  contained in 
$
P_{\sigma_1}\cup\cdots\cup P_{\sigma_i}
$
that  can be  mapped to  vertices of \(B_t\).
By assumption, there exists a set of \(|B_t|\) labels from \(P\) that admit a one-to-one mapping with  \(B_t\). Therefore,
$
g_q=|B_t|,
$
and the greedy batch procedure selects a set \(L_t\subseteq P\) that admits such a mapping.

It remains to compare $L_t$ with any other such set $X\subseteq P$. Let
$
b_1\le\cdots\le b_m$ and  $x_1\le\cdots\le x_m,$  
be their respective sorted start values, where $m=|B_t|$.
Suppose, by contradiction, that
$
b_j>x_j
$
for some $j$. Recalling that  every start value occurring in $P$ is one among
$\sigma_1,\ldots,\sigma_q$, we can write
$
x_j=\sigma_i.
$
Then $X$ contains at least $j$ labels in $
P_{\sigma_1}\cup\cdots\cup P_{\sigma_i}.
$
Since these labels are assignable to $B_t$, by maximality of $g_i$
we get 
$g_i\ge j.$
This implies that the greedy procedure  selects at least $j$ labels from the first
$i$ classes. Hence, we get 
$
b_j\le\sigma_i=x_j,
$
a contradiction. Therefore
$
b_j\le x_j
\text{ for every }j\in[m].
$
We can then conclude that
$$|\{\,\lbl\in L_t:s(\lbl)\ge l\,\}|
\le
|\{\,\lbl\in X:s(\lbl)\ge l\,\}|,$$
for each  $l$.
\end{proof}
Lemma~\ref{lem:dominance} shows that the greedy choice made within a batch
preserves feasibility for the remaining vertices. We can therefore combine
this choice with the elimination of obsolete labels and with the truncation of
each start class. This yields the following feasibility algorithm for a fixed
multiplicity vector $\bk$.

\medskip

\noindent \textbf{Greedy feasibility algorithm.} Fix a multiplicity vector $\bk$.
The \emph{greedy feasibility algorithm} starts with an empty pool $P$ and
processes the batches $B_1,B_2,\ldots,B_n$
in this order.

\begin{itemize}
\item Before processing $B_t$, it adds to the current pool $P$ all labels $\lbl$ satisfying
$
e(\lbl)=t.
$

\item Apply the {\em greedy batch procedure} to $B_t$.
If the greedy batch procedure fails to saturate
$B_t$, the algorithm terminates with failure.
Otherwise, the selected labels are removed from
the pool $P$ which, if $t<n$, is updated as follows:
\begin{enumerate}[label=(\alph*)]
\item delete from $P$ each label $\lbl$ with
$
s(\lbl)<\lambda_t;
$
\item for each remaining start value $s$, if $P_s$ contains at least
$\Delta+1$ labels, keep an arbitrary $\Delta+1$ of them and delete the
others.
\end{enumerate}
\end{itemize}
If all batches are processed, the algorithm terminates successfully.

\begin{proposition}\label{prop:greedy}
For a fixed multiplicity vector $\bk$, the \emph{greedy feasibility algorithm}
terminates with success if and only if 
$\bk$ is feasible. 
\end{proposition}

\begin{proof}
By Lemma~\ref{lem:matching}, it is sufficient
to prove that the algorithm terminates successfully
if and only if $\bk$ admits an assignment of labels
satisfying the conditions of that lemma.
If the algorithm terminates successfully, then each vertex receives a distinct label. If $\lbl$ is assigned to a vertex $v\in B_t$, then
\[
e(\lbl)\le t=r(v)
\qquad\text{and}\qquad
l(v)\le s(\lbl).
\]
Hence,  the resulting assignment satisfies Lemma~\ref{lem:matching}.

\medskip
Assume now  that $\bk$ admits a feasible assignment. We prove
by induction on $t$ that, immediately before processing each batch $B_t$ and  after the labels with end $t$ have been added to the pool, the current pool, augmented with 
 the labels that become available at later steps, admits a feasible
assignment of all vertices that remain to be processed.

For $t=1$, this follows from the assumed feasibility of $\bk$, since the
current pool augmented  with all future labels contains all labels available
under $\bk$.

Assume that the claim holds before processing $B_t$. Every label assigned
to a vertex of $B_t$ has end at most $t$. Hence, it  is already contained in the current pool. Therefore $B_t$ can receive distinct labels from the current pool.

By Lemma~\ref{lem:dominance}(ii), the greedy batch procedure selects a set
$L_t\subseteq P$ of $|B_t|$ labels that saturates $B_t$. Moreover, for
every other saturating set $X\subseteq P$ and every $l$,
\[
|\{\,\lbl\in L_t:s(\lbl)\ge l\,\}|
\le
|\{\,\lbl\in X:s(\lbl)\ge l\,\}|.
\]
As a consequence,
\[
A_{P\setminus L_t}(l)
=
A_P(l)-|\{\,\lbl\in L_t:s(\lbl)\ge l\,\}|
\ge
A_P(l)-|\{\,\lbl\in X:s(\lbl)\ge l\,\}|
=
A_{P\setminus X}(l).
\]

Consider now a feasible continuation after mapping 
$X$ to $B_t$: Some remaining vertices will receive
labels from $P\setminus X$ and  the others will receive
labels that become available at later steps.
\\
By Lemma~\ref{lem:dominance}(i), the labels  from
$P\setminus X$ can be replaced  by
labels in $P\setminus L_t$, preserving
feasibility.
The assignments using future labels are left
unchanged. Since the current pool and the
future labels are disjoint, we have that the greedy choice 
preserves the
existence of a feasible continuation.
  
\medskip

For \(t<n\), we show now that,  the subsequent reduction of
\(P\setminus L_t\) preserves feasibility of $\bk$. 
Let $P'$ denote the pool after removing $L_t$. 

We first suppose that
$\lbl\in P'$ satisfies
$
s(\lbl)<\lambda_t.
$
Any  vertex $v$ that remains to be processed has $r(v)>t$, and by the
definition of $\lambda_t$, we get 
$l(v)\ge\lambda_t.$
Hence, we have that 
$
s(\lbl)<l(v),
$
which implies that  no remaining vertex can use $\lbl$. Such labels may therefore be deleted.

Now fix a start value $s\ge\lambda_t$. Every label currently in the pool has
end at most $t$. If a remaining vertex $v$ can use a label with start $s$,
then we have that
\[
l(v)\le s\le e(\lbl)\le t<r(v).
\]
This implies that 
$s\in[l(v),r(v)],
$
and, therefore
$
v\in N[I_s].
$
This in turn implies that at most
$
|N[I_s]|\le\Delta+1
$
remaining vertices can  use labels with start $s$.
\\
Moreover, all labels in the current pool having  start $s$ are
interchangeable. Therefore,   no feasible continuation can require more than
$\Delta+1$ of them. Thus, if the start class $P'_s$ contains more than $\Delta+1$ labels, one can preserve feasibility by  keeping an
arbitrary choice of $\Delta+1$ labels and deleting the others.

Inducting over $t=1,\ldots,n$ shows that the algorithm terminates successfully if $\bk$ is feasible.
\end{proof}

We now make the greedy update for a single batch explicit. Suppose that, for each \(i\in[q]\), a set of \(x_i\le c_i\) labels is selected from \(P_{\sigma_i}\), and define
\[
X_i=x_1+\cdots+x_i,
\qquad
X_0=0.
\]
Since \(X_i\) is exactly the number of selected labels whose start is at most \(\sigma_i\), by \eqref{eq:prefix-matchability} the selected labels can be assigned injectively to vertices of \(B_t\) if and only if
\[
X_i\le a_i
\qquad\text{for every }i\in[q].
\]

\begin{lemma}\label{lem:batch}
Let $x_i$ be the number of labels selected by the greedy batch procedure from
\(P_{\sigma_i}\), and let
$
X_i=x_1+\cdots+x_i,
\ X_0=0.
$
Then:
\begin{enumerate}[label=(\roman*)]
\item 
$
x_i=\min\{\,c_i,\;a_i-X_{i-1}\,\},
$
for each $i=1,    \ldots, q$.
\item The batch $B_t$ can be saturated if and only if
$
X_q=|B_t|.
$
\item Given the values $c_i$ and the left support endpoints $l(v)$ for
$v\in B_t$, all values $x_i$ can be computed in time
$O\bigl(q+|B_t|\log |B_t|\bigr).
$
\end{enumerate}
\end{lemma}

\begin{proof}
\noindent\textbf{(i)} The greedy batch procedure processes the start classes
$
P_{\sigma_1},P_{\sigma_2},\ldots,P_{\sigma_q}
$
in this order.

Suppose that, before processing $P_{\sigma_i}$, the procedure has selected
$
X_{i-1}=x_1+\cdots+x_{i-1}
$
labels. 
Since the selected labels are assignable, the prefix condition implies
$
X_{i-1}\le a_{i-1}\le a_i
$ for $i>1$; for $i=1$ this is immediate from $X_0=0\leq a_1$.

At most $c_i$ labels can be selected from $P_{\sigma_i}$. Moreover, 
the prefix condition requires that 
$
X_i=X_{i-1}+x_i\le a_i.
$
Knowing that the greedy procedure selects as many labels as possible while preserving
assignability, we get that
$
x_i=
\min\{\,c_i,\;a_i-X_{i-1}\,\}.
$

\medskip
\noindent\textbf{(ii)}
After all classes have been processed, the total number of selected labels is
$X_q$. In case $X_q=|B_t|$
we have that  the selected labels can be mapped  to distinct vertices of $B_t$ saturating the batch.

Conversely, if $B_t$ is saturable, then by
Lemma~\ref{lem:dominance}(ii) the greedy batch procedure selects a saturating set. This means that it selects exactly  $X_q=|B_t|.$
Therefore, (ii) holds.

\medskip
\noindent\textbf{(iii)}
We can sort the left support endpoints of all
vertices in $B_t$, including repetitions, in time
$O\bigl(|B_t|\log |B_t|\bigr).$
Knowing that  $\sigma_1<\cdots<\sigma_q$, we have that the values
$a_i$ can then be computed by a single scan in time
$O(q+|B_t|)$. The values $x_i$ and $X_i$ can be  subsequently computed sequentially in $O(q)$ time. Therefore, the total running time is $O\bigl(q+|B_t|\log |B_t|\bigr).$
\end{proof}

\subsection{The dynamic program}\label{sec:DPalgorithm}
We can now turn the preceding structural results into a dynamic program.
The algorithm processes the batches
\[
B_1,B_2,\ldots,B_n
\]
from $1$  to $n$. At each step, it chooses (in all possible ways) the number of watchers located at the current  anchor $I_t$, adds the new    available  labels to the pool, processes
the current batch by the greedy batch procedure, and  applies the pool
reduction.

\paragraph{States and transitions.}

Let $t<n$. At the end of step $t$, that is,
after processing $B_t$, the labels of the vertices
that remain to be processed can contain watchers
located at already processed anchors only if these
anchors belong to the active window $[\lambda_t,t]$.
By
Lemma~\ref{lem:window}, every optimal normalized
watching system satisfies  
\[
\sum_{j=\lambda_t}^{t}k_j\le\beta.
\]
Notice that the dynamic program does not store labels individually. Instead, labels are
grouped according to their start value, and only the number of retained unused
labels in each start class is stored. By
Proposition~\ref{prop:greedy}, each such number may be truncated at
$\Delta+1$ after a batch has been processed.

\begin{table}[t]
\centering
\small
\renewcommand{\arraystretch}{1.15}
\begin{tabular}{p{0.20\textwidth} p{0.72\textwidth}}
\hline
\textbf{Notation} & \textbf{Meaning} \\
\hline

$\tau_1<\cdots<\tau_p$
& Anchor indices in the current active window carrying at least one watcher,
that is, $k_{\tau_i}>0$. \\

$\mathcal S_t$
& Dynamic-programming state after processing batch $B_t$, represented by the
ordered list of triples
$\bigl(\tau_i,k_{\tau_i},c(\tau_i)\bigr)$. \\

$\mathcal D_t$
& Set of all states obtained after processing batch $B_t$. \\

$\operatorname{val}(\mathcal S_t)$
& Minimum total number of watchers located at
$I_1,\ldots,I_t$ by a partial solution producing $\mathcal S_t$. \\

$\ktot'$
& Total number of watchers in the temporary interval
$[\lambda_t,t+1]$ during the transition from $B_t$ to $B_{t+1}$. \\


$\omega_A$
& Maximum number of anchors containing a common point. \\

$\omega(G)$
& Clique number of $G$. \\

\hline
\end{tabular}
\caption{Notation used in the dynamic program and its complexity analysis.}
\label{tab:notation-dp}
\end{table}

\paragraph{The state.}
At the end of step $t$ , let
$\tau_1<\tau_2<\cdots<\tau_p$
be the indices in the active window $[\lambda_t,t]$ with positive multiplicity, that is,
$k_{\tau_i}>0.$
A state is the ordered list
\[
\mathcal S_t=
\Bigl(
(\tau_1,k_{\tau_1},c(\tau_1)),
\ldots,
(\tau_p,k_{\tau_p},c(\tau_p))
\Bigr),
\]
where
$c(\tau_i)=\min\{|P_{\tau_i}|,\Delta+1\}$ 
is the number of  unused labels having start $\tau_i$.


Denote by  $\mathcal D_t$  the set of states obtained after processing $B_t$.
We associate to each state $\mathcal S_t\in\mathcal D_t$  the value
$
\operatorname{val}(\mathcal S_t)
$
which represents the minimum, over all partial solutions that give the state $\mathcal S_t$, of the total number of watchers located at $I_1,\ldots,I_t$.

\medskip
\paragraph{Step $0$.}Initially there is only the 
empty state
\[
\mathcal S_0=\emptyset,
\qquad
\operatorname{val}(\mathcal S_0)=0, \qquad \mathcal D_0=\{\mathcal S_0\}.
\]

\paragraph{Step $t$.}
Let $0\le t<n$ and let $
\mathcal S_t\in\mathcal D_t.
$
For every 
$
k_{t+1}\in\{0,\ldots,\beta\},
$
the algorithm extends $\mathcal S_t$ through the following 
sub-steps.

\begin{itemize}
\item[1.] {\bf Choose $
k_{t+1}\in\{0,\ldots,\beta\}.$}\\
Suppose first that $t\ge1$. After processing $B_t$, the state
$\mathcal S_t$ contains  the watcher locations with positive
multiplicity in the active window $[\lambda_t,t]$. However,  these locations may still be needed by vertices of the new batch 
$B_{t+1}$.
Thus, 
one has to consider the  interval 
$[\lambda_t,t+1].$

By the definition of $\lambda_t$, there exists a vertex $v$ with  $l(v)=\lambda_t$ and $r(v)>t.$
This implies that
$
[\lambda_t,t+1]\subseteq[l(v),r(v)].
$
Hence, by  Lemma~\ref{lem:window} we have that  every optimal
normalized watching system satisfies
\[
\sum_{j=\lambda_t}^{t+1}k_j\le\beta.
\]

Accordingly, the algorithm computes
$
\ktot'
=
\sum_{i=1}^{p}k_{\tau_i}+k_{t+1}.
$
\\
If
$
\ktot'>\beta,$
the transition is discarded.
Otherwise, if  $k_{t+1}>0$ then  the new triple $(t+1,k_{t+1},0)$
 is added to a temporary copy of \(\mathcal S_t\); if $k_{t+1}=0$, then the state remains unchanged.

\item[2.] {\bf Introduce the new labels.}
The labels that become available at step $t+1$
are those satisfying $e(\lbl)=t+1$.
We consider only labels whose start value
corresponds to an anchor represented in the
temporary state.
For each such start value $s$, their number is
$C(s,t+1,\bk)$, as given by
Lemma~\ref{lem:numlabels}.

Let  $c(s)$ denote the number of labels  with start $s$ remaining  after processing $B_t$. Define
the temporary count
\[
c'(s)
=
c(s)+C(s,t+1,\bk).
\]
We set 
$c(s)=0$ for   a start value $s$ that was not considered  in the preceding state.

At this step the counts are not yet truncated, since all labels available
before processing $B_{t+1}$ may be considered for  the current batch.

\item[3.] {\bf  Process the batch $B_{t+1}$.}

Let $\sigma_1<\sigma_2<\cdots<\sigma_q$
be the start values for which the  temporary counts are positive, and set
$a_i=|\{\,v\in B_{t+1}:l(v)\le\sigma_i\,\}|.
$

By Lemma~\ref{lem:batch}, the greedy batch procedure selects
\[
x_i=\min\{\, c'(\sigma_i),\;a_i-(x_1+\cdots+x_{i-1})\,\}, \quad i=1,\ldots,q,\]
where $X_0=0$.

If $x_1+\cdots+x_q<|B_{t+1}|,$
then the current pool cannot saturate $B_{t+1}$ and the transition is discarded.
Otherwise, the batch $B_{t+1}$ is saturated. Then the number of available labels is decreased to 
\[
 c''(\sigma_i)=c'(\sigma_i)-x_i,
\qquad i=1,\ldots,q.
\]
For every start value $s$ with $c'(s)=0$,
we set $c''(s)=0$.

\item[4.] {\bf Form the next state.}\\
After $B_{t+1}$ has been processed, the  vertices  that have to be considered are those for which $r(v)>t+1$.
By the definition of $\lambda_{t+1}$, we know that each of these vertices satisfies
$l(v)\ge\lambda_{t+1}.$
Hence, by Proposition~\ref{prop:greedy}, we can delete any label with $s(\lbl)<\lambda_{t+1}$.

For every remaining start value $s\ge\lambda_{t+1}$,  the number of
available labels is set to
\[
\overline c(s)=\min\{c''(s),\Delta+1\}.
\]

Moreover, any anchor with  an  index smaller than $\lambda_{t+1}$ is  now no
longer needed in the state. Hence we consider only the indices in
$
[\lambda_{t+1},t+1]
$
with positive multiplicity, say 
$
\overline \tau_1<\overline  \tau_2<\cdots<\overline \tau_{p'}
$. The resulting state is
\[
\mathcal S_{t+1}
=
\Bigl(
(\overline \tau_1,k_{\overline \tau_1},\overline c(\overline \tau_1)),
\ldots,
(\overline \tau_{p'},k_{\overline \tau_{p'}},\overline c(\overline \tau_{p'}))
\Bigr).
\]

The  value associated with this transition is
$
\operatorname{val}(\mathcal S_t)+k_{t+1}.
$
\end{itemize}

\paragraph{Merging of equal states.}
The above transition is performed for every
$
\mathcal S_t\in\mathcal D_t
$
and every
$
k_{t+1}\in\{0,\ldots,\beta\}.
$
Different transitions may produce the same state $\mathcal S_{t+1}$.
In such a  case the state is stored only once, with value
$
\operatorname{val}(\mathcal S_{t+1})
=
\min
\left\{
\operatorname{val}(\mathcal S_t)+k_{t+1}:
\mathcal S_t\text{ produces }\mathcal S_{t+1}
\right\}.
$
The resulting set of distinct states  is denoted by
$\mathcal D_{t+1}$.

The values associated with states are maintained
separately for each dynamic-programming level.

\paragraph{Termination.}
After processing $B_n$, no vertices remain. This implies that each successful computation ends in the empty state. 
We can then conclude 
 that the 
final state gives   the minimum total number of watchers in any feasible vector.

\begin{theorem}\label{thm:quasipoly}
The watching number of an interval graph with $N$ vertices and maximum degree
$\Delta$ can be computed in time
$
O(N \log N)  \Delta^{O(\log\Delta)}.
$
\end{theorem}

\begin{proof}{}
We first prove the correctness of the proposed algorithm.
By Lemma~\ref{lem:norm}, it is sufficient to consider  watching
systems described by multiplicity vectors
$
\bk=(k_1,\ldots,k_n)
$.\\
Fix any such vector $\bk$. Consider the execution
of step $t+1$.
By Lemma~\ref{lem:numlabels}, for any start value
$s$ represented in the temporary state, the number
of labels with start $s$ and end $t+1$ is
$C(s,t+1,\bk)$.
Sub-step 2 adds these new labels to the already
available ones.

The current batch $B_{t+1}$ is then processed using the greedy batch
procedure. By Lemma~\ref{lem:batch}, the recurrence
$
x_i=\min\{\,c_i,\;a_i-X_{i-1}\,\}
$
gives  the number of labels selected in each start class; moreover,    the
batch can be saturated if and only if
$
X_q=|B_{t+1}|.
$
Thus Sub-step 3 succeeds  when the current pool can saturate the batch.

According to  Proposition \ref{prop:greedy}, after the batch is processed, Sub-step 4 performs  the pool reduction. We recall that: labels with start smaller than
$\lambda_{t+1}$ are useless for all remaining vertices; for every
remaining start value it is sufficient to retain at most $\Delta+1$ unused
labels. Notice that, since labels having the same start value are interchangeable for all
remaining vertices, their identities need not be stored.

The state also retains the multiplicity $k_{\tau}$ of every 
anchor  $\tau$ (if carrying at least one watcher, that is, $k_{\tau}\geq 1$) in the active window, even when its current label count is zero.
Consequently, we can see that the algorithm maintains all information needed to construct labels at later steps. Indeed, if a future label has start $s\ge\lambda_t$, then the part
of the label corresponding to watchers located at  anchors up to $t$ depends only on the
multiplicities in
$
[s,t]\subseteq[\lambda_t,t],
$
which are represented in the state.

By  Proposition~\ref{prop:greedy}, we then have that, for each multiplicity
vector considered by the dynamic program, the corresponding sequence of
transitions succeeds if and only if the vector admits a mapping satisfying
the conditions of Lemma~\ref{lem:matching}.

It remains to verify that the restrictions imposed by the dynamic program do
not exclude the optimal solutions. Let $\bk$ be the multiplicity vector 
corresponding to an optimal solution. By Lemma~\ref{lem:window}, we have that 
for any $v\in V$ it holds that
\[
\sum_{j=l(v)}^{r(v)}k_j\le\beta
\qquad\text{for every }v\in V.
\]
In particular, since $I_t$ belongs to its own closed neighborhood, we know that
$
l(I_t)\le t\le r(I_t).
$
As a consequence, we have
$k_t\le\beta$, for every $t\in[n]$.
We can then conclude that  each value $k_t$ of the optimal vector is tested
by the dynamic program.

Moreover, consider a transition from $t$ to $t+1$ with $t\ge 1$. By the
definition of $\lambda_t$, there exists a vertex $v$ such that
$l(v)=\lambda_t$ and 
$r(v)>t.$
It follows that
$
[\lambda_t,t+1]\subseteq[l(v),r(v)].
$
By applying  the  bound of Lemma \ref{lem:window}, we   get 
\[
\sum_{j=\lambda_t}^{t+1}k_j\le\beta.
\]
Therefore, we know that  the optimal vector is never discarded by the test
$\ktot'>\beta$. We stress that for $t=0$, this test  becomes
$k_1\le\beta$, which has already been established.

Hence, at least one optimal normalized multiplicity vector is represented by a
successful path of the dynamic program. Conversely, every successful path
defines a feasible multiplicity vector and, by
Lemma~\ref{lem:matching}, a watching system. 
Since the possible continuations of a partial
solution depend only on its current state,
among all partial solutions producing the same
state, it is sufficient to retain one of minimum cost.
We can then conclude that the quantity
\[
\min_{\mathcal S_n\in\mathcal D_n}
\operatorname{val}(\mathcal S_n)
\]
is  the minimum size of a normalized watching system. By
Lemma~\ref{lem:norm}, this minimum is $\w(G)$.

\medskip

\noindent \textbf{Time Complexity.}
We first preprocess the interval representation. The inclusion-maximal
intervals can be identified after sorting the interval endpoints. Since their
left-to-right order is also the order of their right endpoints, the rightmost
inclusion-maximal interval intersecting each vertex, and hence the anchors,
can be found by binary search. Once the anchors
$
I_1,\ldots,I_n
$
are known, the values $l(v)$ and $r(v)$ can likewise be found by binary search.
The batches $B_1,\ldots,B_n$ can be  obtained by grouping the vertices according
to $r(v)$. The values
\[
\lambda_t=\min\{\,l(v):r(v)>t\,\}
\]
can be obtained by a simple right-to-left  computation. The maximum degree $\Delta$ can also be computed
in $O(N\log N)$ time by sorting the interval
endpoints and counting the intervals
intersecting each vertex.

We now bound the number of dynamic-programming states. 
Fix a step $t<n$. By the definition of $\lambda_t$, there exists a vertex
$v$ such that
$
l(v)=\lambda_t
\text{ and }
r(v)>t.
$
This implies that
$
[\lambda_t,t+1]\subseteq[l(v),r(v)].
$
Therefore, we get that all the  anchors with indices in $[\lambda_t,t+1]$ belong to $N[v]$.
Moreover, recalling that 
$|N[v]|\le\Delta+1,
$
we have
$|[\lambda_t,t]|\le\Delta.$
\\
A state after processing $B_t$ has the form
\[
\mathcal S_t=
\Bigl(
(\tau_1,k_{\tau_1},c(\tau_1)),
\ldots,
(\tau_p,k_{\tau_p},c(\tau_p))
\Bigr),
\]
where the indices $\tau_i$ belong to the active window $[\lambda_t,t]$.
Moreover,
$\sum_{i=1}^p k_{\tau_i}\le\beta,$ and $p\le\beta$.
\\
For each stored triple, there are at most $\Delta$ possible anchor positions, at most $\beta$ possible positive multiplicities, and $\Delta+2$ possible
values of the truncated count
$
c(\tau_i)\in\{0,\ldots,\Delta+1\}.
$
Therefore, 
the maximum number of states at any given step is upper bounded by 
\[
\bigl(1+\Delta\beta(\Delta+2)\bigr)^\beta.
\]
Recalling that 
$\beta=4\left\lceil\log_2(\Delta+2)\right\rceil=O(\log\Delta),$
we obtain that the  number of states  is  
\[
\Delta^{O(\beta)}
=
\Delta^{O(\log\Delta)}.
\]

\medskip
We evaluate now the cost of a transition.
From each state $\mathcal S_t$, the dynamic program considers
$\beta+1=O(\log\Delta)$
possible values of $k_{t+1}$.
\\
Fix one such choice. The state $\mathcal S_t$ contains at most $\beta$
triples, and the temporary state obtained after adding the new anchor contains
at most $\beta+1$ triples.
\begin{itemize}
\item    
Sub-step 1 requires $O(\beta)$ time.
\item 
In Sub-step 2, at most $\beta+1$ label classes are updated. Using prefix sums of
the stored multiplicities, all quantities
\[
C(s,t+1,\bk)
\]
can be computed in $O(\beta)$ arithmetic operations. Since the total
multiplicity  is at most $\beta$, each such quantity
is at most $2^\beta$ and therefore requires $O(\log\Delta)$ bits.
\item 
For Sub-step 3, let
$\sigma_1<\cdots<\sigma_q,
$ for some  $q\le\beta+1,$
be the start values having positive temporary counts. The left support
endpoints of the vertices of each batch are sorted once in preprocessing.
Hence each value
$a_i=|\{\,v\in B_{t+1}:l(v)\le\sigma_i\,\}|$
can be obtained by binary search in $O(\log N)$ time. All values $a_i$ are
therefore computed in $O(\beta\log N)$ time, and the recurrence of
Lemma~\ref{lem:batch} is then evaluated in $O(\beta)$ time.
\item 
Sub-step 4, consisting of deleting obsolete triples and truncating the remaining
counts, also takes $O(\beta)$ time.
\end{itemize}
Therefore, we have that a transition can be generated in
$
O(\beta\log N)=O(\log \Delta \log N)
$
time.

The states at each level can be stored in a
balanced search tree, using their ordered lists
of triples as keys.
Since each state contains $O(\beta)$ triples
and there are $\Delta^{O(\log\Delta)}$ states
at each level, searching for or inserting
a state requires $O(\beta\log^2\Delta)$ time.
This additional factor is absorbed by
$\Delta^{O(\log\Delta)}$.

\medskip
Overall, the time complexity is
\[
N\cdot
\Delta^{O(\log\Delta)}
\cdot O(\beta)
\cdot O(\beta\log N+\beta\log^2\Delta)
=
O(N\log N)\Delta^{O(\log\Delta)}.
\]
\end{proof}

\begin{algorithm}[t!]
\caption{Dynamic program for the watching number}
\label{alg:dp}
\KwIn{The anchors $I_1,\ldots,I_n$, the batches $B_1,\ldots,B_n$,
the values $\lambda_1,\ldots,\lambda_n$, and the bounds $\beta$ and $\Delta$.}
\KwOut{The watching number $\w(G)$.}

$\mathcal D_0\gets\{\emptyset\}$\;
$\operatorname{val}(\emptyset)\gets 0$\;

\For{$t\gets 0$ \KwTo $n-1$}{
    $\mathcal D_{t+1}\gets\emptyset$\;

    \ForEach{$\mathcal S_t\in\mathcal D_t$}{
        \For{$k_{t+1}\gets 0$ \KwTo $\beta$}{

            \tcp{Step 1: Choose the multiplicity at $I_{t+1}$}

            $\ktot'
            \gets
            \displaystyle
            \sum_{(\tau,k_\tau,c(\tau))\in\mathcal S_t} k_\tau
            +k_{t+1}$\;

            \lIf{$\ktot'>\beta$}{
                \textbf{continue}
            }

            $\mathcal S\gets\mathcal S_t$\;

            \lIf{$k_{t+1}>0$}{
                append $(t+1,k_{t+1},0)$ to $\mathcal S$
            }

            \tcp{Step 2: Introduce labels with end $t+1$}

            \ForEach{$(\tau,k_\tau,c(\tau))\in\mathcal S$}{
                \eIf{$\tau=t+1$}{
                    $c(\tau)\gets
                    c(\tau)+(2^{k_{t+1}}-1)$\;
                }{
                    $c(\tau)\gets
                    c(\tau)
                    +(2^{k_\tau}-1)
                    2^{\sum_{j=\tau+1}^{t}k_j}
                    (2^{k_{t+1}}-1)$\;
                }
            }

            \tcp{Step 3: Greedily process $B_{t+1}$}

            Let $\sigma_1<\cdots<\sigma_q$ be the start values with
            positive counts in $\mathcal S$\;
            $X\gets 0$\;

            \For{$i\gets 1$ \KwTo $q$}{
                $a_i\gets
                |\{\,v\in B_{t+1}:l(v)\le\sigma_i\,\}|$\;

                $x_i\gets
                \min\{\,c(\sigma_i),\,a_i-X\,\}$\;

                $c(\sigma_i)\gets c(\sigma_i)-x_i$\;
                $X\gets X+x_i$\;
            }

            \lIf{$X<|B_{t+1}|$}{\textbf{continue}}

            \tcp{Step 4: Reduce the pool and form the next state}

            delete from $\mathcal S$ every triple
            $(\tau,k_\tau,c(\tau))$ with
            $\tau<\lambda_{t+1}$\;

            \lForEach{$(\tau,k_\tau,c(\tau))\in\mathcal S$}{
                $c(\tau)\gets
                \min\{c(\tau),\Delta+1\}$
            }

            Let $\mathcal S_{t+1}$ be the resulting ordered list of triples\;

            $C\gets
            \operatorname{val}(\mathcal S_t)+k_{t+1}$\;

            \eIf{$\mathcal S_{t+1}\notin\mathcal D_{t+1}$}{
                insert $\mathcal S_{t+1}$ into $\mathcal D_{t+1}$\;
                $\operatorname{val}(\mathcal S_{t+1})\gets C$\;
            }{
                $\operatorname{val}(\mathcal S_{t+1})
                \gets
                \min\{
                    \operatorname{val}(\mathcal S_{t+1}),
                    C
                \}$\;
            }
        }
    }
}

\Return{$\displaystyle
\min_{\mathcal S_n\in\mathcal D_n}
\operatorname{val}(\mathcal S_n)$}\;
\end{algorithm}

\subsection{Bounded number of anchors through a point.}

\begin{proposition}
\label{prop:boundedclique}
Let $\omega_A$ be the maximum number of anchors containing a common point, and
let $\omega(G)$ be the clique number of $G$. Then
$
\omega_A\le \omega(G),
$
and $\w(G)$ can be computed in time
$
N\cdot
\Delta^{O(\omega_A)}
\cdot
\operatorname{poly}(\omega_A,\log\Delta,\log N).
$
In particular, the problem is polynomial-time solvable on classes of interval
graphs with bounded clique number.
\end{proposition}

\begin{proof} 
Consider the dynamic program of Theorem~\ref{thm:quasipoly}. Fix a step $t<n$. By the definition of $\lambda_t$, there exists a vertex
$v$ such that
$
l(v)=\lambda_t
\text{ and } r(v)>t.$
Hence the active window $[\lambda_t,t]$ is
contained in the support $[l(v),r(v)]$.
By Lemma~\ref{lem:supports}, every anchor in the support of $v$ contains one
of the two endpoints of $v$. Since at most $\omega_A$ anchors contain any
given point, the active window contains at most
$ 2\omega_A $ anchors.
At a fixed step, a state therefore involves at most $2\omega_A$ anchor
positions. For each such position, the multiplicity has at most $\beta+1$
possible values and the retained label count has at most $\Delta+2$ possible
values. Since $\beta=O(\log\Delta)$,
the number of states at one step is at most
\[
\bigl((\beta+1)(\Delta+2)\bigr)^{2\omega_A}
=
\Delta^{O(\omega_A)}.
\]

There are at most $N$ dynamic-programming levels, each state has
$O(\log\Delta)$ possible choices for the next multiplicity, and each
transition can be processed in polynomial time in
$\omega_A$, $\log\Delta$, and $\log N$. Therefore the total running time is
\[
N\cdot
\Delta^{O(\omega_A)}
\cdot
\operatorname{poly}(\omega_A,\log\Delta,\log N).
\]
Finally, all anchors containing a common point form a clique, so
$
\omega_A\le\omega(G).$
Thus, a bounded clique number implies a bounded $\omega_A$, and the running time is
polynomial.
\end{proof}

\subsection{An example}\label{sec:example}

\begin{figure}[ht]
\centering
\begin{tikzpicture}[x=1.0cm,y=0.55cm]
  \draw[->,gray] (-0.3,0) -- (12.6,0);
  \foreach \x in {0,...,12} {
    \draw[gray] (\x,0.12) -- (\x,-0.12) node[below,font=\scriptsize] {\x};
  }

  \draw[line width=2.2pt] (0,6)    -- (4,6)
    node[midway,above,font=\small] {$I_1$};
  \draw[line width=2.2pt] (2,7.5)  -- (7,7.5)
    node[midway,above,font=\small] {$I_2$};
  \draw[line width=2.2pt] (5,9)    -- (10,9)
    node[midway,above,font=\small] {$I_3$};
  \draw[line width=2.2pt] (8,10.5) -- (12,10.5)
    node[midway,above,font=\small] {$I_4$};

  \fill[red] (2,6) circle (3.2pt)
    node[below,font=\scriptsize,text=red] {$a$};
  \fill[red] (4.5,7.5) circle (3.2pt)
    node[below,font=\scriptsize,text=red] {$b$};
  \fill[red] (7.5,9) circle (3.2pt)
    node[below,font=\scriptsize,text=red] {$c$};
  \fill[red] (10,10.5) circle (3.2pt)
    node[below,font=\scriptsize,text=red] {$d$};

  \node[font=\scriptsize,anchor=west] at (4.1,6) {$[1,2]$};
  \node[font=\scriptsize,anchor=west] at (7.1,7.5) {$[1,3]$};
  \node[font=\scriptsize,anchor=west] at (10.1,9) {$[2,4]$};
  \node[font=\scriptsize,anchor=west] at (12.1,10.5) {$[3,4]$};

  \draw[line width=1pt] (0,2) -- (1,2);
  \node[font=\small,anchor=south] at (0.5,2) {$v_1$};
  \node[font=\scriptsize,anchor=north] at (0.5,2) {$[1,1]$};

  \fill (3,3.4) circle (2pt);
  \node[font=\small,anchor=south] at (3,3.4) {$v_2$};
  \node[font=\scriptsize,anchor=north] at (3,3.4) {$[1,2]$};

  \fill (6,2) circle (2pt);
  \node[font=\small,anchor=south] at (6,2) {$v_3$};
  \node[font=\scriptsize,anchor=north] at (6,2) {$[2,3]$};

  \draw[line width=1pt] (4,3.4) -- (6,3.4);
  \node[font=\small,anchor=south] at (5,3.4) {$v_4$};
  \node[font=\scriptsize,anchor=north] at (5,3.4) {$[1,3]$};

  \draw[line width=1pt] (9,2) -- (10,2);
  \node[font=\small,anchor=south] at (9.5,2) {$v_5$};
  \node[font=\scriptsize,anchor=north] at (9.5,2) {$[3,4]$};

  \draw[line width=1pt] (11,3.4) -- (12,3.4);
  \node[font=\small,anchor=south] at (11.5,3.4) {$v_6$};
  \node[font=\scriptsize,anchor=north] at (11.5,3.4) {$[4,4]$};
\end{tikzpicture}
\caption{The  graph. Thick segments are the four anchors; thin segments
and dots are the remaining vertices ($v_2$ and $v_3$ are point vertices).
The small labels are the supports $[l(v),r(v)]$. The red dots are the four
watchers of the optimal solution $\bk=(1,1,1,1)$.}
\label{fig:example}
\end{figure}
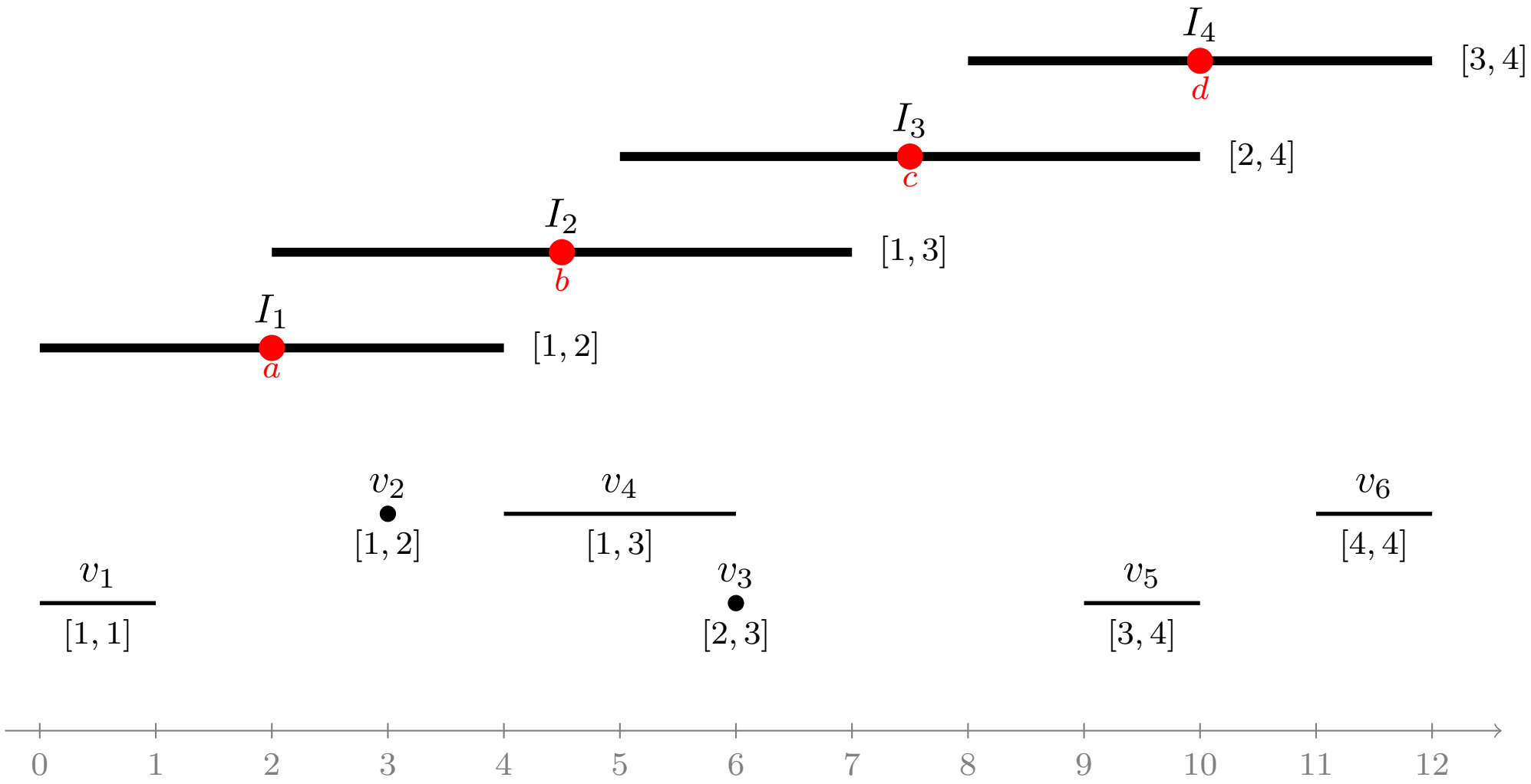

We run the dynamic program of Theorem~\ref{thm:quasipoly} on the graph of
Figure~\ref{fig:example}. It has $N=10$ vertices: four anchors
\[
I_1=[0,4],\qquad I_2=[2,7],\qquad I_3=[5,10],\qquad I_4=[8,12],
\]
and six further vertices
\[
v_1=[0,1],\qquad
v_2=[3,3],\qquad
v_3=[6,6],\qquad
v_4=[4,6],\qquad
v_5=[9,10],\qquad
v_6=[11,12].
\]

\paragraph{Supports, batches, and active-window parameters.}
The supports are
$[1,1]$ for $v_1$,
$[1,2]$ for $I_1,v_2$,
$[1,3]$ for $I_2,v_4$,
$[2,3]$ for $v_3$,
$[2,4]$ for $I_3$,
$[3,4]$ for $I_4,v_5$, and
$[4,4]$ for $v_6$.
Hence
\[
B_1=\{v_1\},\qquad
B_2=\{I_1,v_2\},\qquad
B_3=\{I_2,v_3,v_4\}, \qquad \text{and} \qquad 
B_4=\{I_3,I_4,v_5,v_6\}.
\]

The active-window parameters are
$
\lambda_1=1,\quad
\lambda_2=1,\quad
\lambda_3=2,\quad
\lambda_4=+\infty.
$







\paragraph{State tables.}
Tables~\ref{tab:step1}--\ref{tab:step4}
illustrate selected transitions of the dynamic program.
Each row corresponds to one choice of $k_t$ from a
given incoming state.
The columns give the temporary label counts $c'(s)$
after the introduction of the labels with end $t$,
the greedy values $x_s$, and the outgoing state.
In these tables, $x_s$ denotes the number of selected
labels having start value $s$, with $x_s=0$ if the
corresponding start class is empty.
Transitions that cannot saturate the current batch
are marked as \emph{pruned}.

\begin{table}[ht]
\centering\small\renewcommand{\arraystretch}{1.3}
\caption{Step $t=1$: $B_1=\{v_1\}$, $l(v_1)=1$, and $a_1=1$.}
\label{tab:step1}
\begin{tabular}{|c|c|c|c|c|c|}
\hline from &
$k_1$ & new labels ($s=1,e=1$) & $x_1$ & outgoing state & cost\\\hline
$\emptyset$ &$1$ & $c'(1)=1$ & $1$ & $S_1=\{(1,1,0)\}$
    & $1$\\\hline $\emptyset$ &
$2$ & $c'(1)=3$ & $1$ & $S_2=\{(1,2,2)\}$
    & $2$\\\hline
\end{tabular}
\end{table}

\begin{table}[ht]
\centering\small\renewcommand{\arraystretch}{1.3}
\caption{Step $t=2$: $B_2=\{I_1,v_2\}$ and both vertices have left support
endpoint $1$.}
\label{tab:step2}
\begin{tabular}{|c|c|p{3.2cm}|cc|c|c|}
\hline
from & $k_2$ & pool before $B_2$ & $x_1$ & $x_2$ & outgoing state & cost\\\hline
\multirow{3}{*}{$S_1$}
  & $0$ & $c'(1)=0$
    & \multicolumn{2}{c|}{\emph{pruned}}
    & --- & ---\\
  & $1$ & $c'(1)=1,\ c'(2)=1$
    & $1$ & $1$ & $A=\{(1,1,0),(2,1,0)\}$ & $2$\\
  & $2$ & $c'(1)=3,\ c'(2)=3$
    & $2$ & $0$ & $B=\{(1,1,1),(2,2,3)\}$ & $3$\\\hline
\multirow{2}{*}{$S_2$}
  & $0$ & $c'(1)=2$
    & $2$ & $0$ & $C=\{(1,2,0)\}$ & $2$\\
  & $1$ & $c'(1)=5,\ c'(2)=1$
    & $2$ & $0$ & $D=\{(1,2,3),(2,1,1)\}$ & $3$\\\hline
\end{tabular}
\end{table}

\begin{table}[ht]
\centering\small\renewcommand{\arraystretch}{1.3}
\caption{Step $t=3$: $B_3=\{I_2,v_3,v_4\}$, with
$l(I_2)=l(v_4)=1$ and $l(v_3)=2$.}
\label{tab:step3}
\begin{tabular}{|c|c|p{4.0cm}|ccc|c|c|}
\hline
from & $k_3$ & pool before $B_3$ & $x_1$ & $x_2$ & $x_3$ & outgoing state & cost\\\hline
\multirow{3}{*}{$A$}
  & $0$ & $c'(1){=}0,\ c'(2){=}0$
    & \multicolumn{3}{c|}{\emph{pruned}}
    & --- & ---\\
  & $1$ & $c'(1){=}2,\ c'(2){=}1,\ c'(3){=}1$
    & $2$ & $1$ & $0$ & $E=\{(2,1,0),(3,1,1)\}$ & $3$\\
  & $2$ & $c'(1){=}6,\ c'(2){=}3,\ c'(3){=}3$
    & $2$ & $1$ & $0$ & $F=\{(2,1,2),(3,2,3)\}$ & $4$\\\hline
\multirow{3}{*}{$C$}
  & $0$ & $c'(1)=0$
    & \multicolumn{3}{c|}{\emph{pruned}}
    & --- & ---\\
  & $1$ & $c'(1)=3,\ c'(3)=1$
    & $2$ & $0$ & $1$ & $G=\{(3,1,0)\}$ & $3$\\
  & $2$ & $c'(1)=9,\ c'(3)=3$
    & $2$ & $0$ & $1$ & $H=\{(3,2,2)\}$ & $4$\\\hline
$B$ & $1$
  & $c'(1){=}5,\ c'(2){=}6,\ c'(3){=}1$
    & $2$ & $1$ & $0$ & $I=\{(2,2,5),(3,1,1)\}$ & $4$\\\hline
$D$ & $1$
  & $c'(1){=}9,\ c'(2){=}2,\ c'(3){=}1$
    & $2$ & $1$ & $0$ & $J=\{(2,1,1),(3,1,1)\}$ & $4$\\\hline
\end{tabular}
\end{table}

\begin{table}[ht]
\centering\small\renewcommand{\arraystretch}{1.3}
\caption{Step $t=4$: $B_4=\{I_3,I_4,v_5,v_6\}$, with
$l(I_3)=2$, $l(I_4)=l(v_5)=3$, and $l(v_6)=4$.}
\label{tab:step4}
\begin{tabular}{|c|c|p{4.2cm}|cccc|c|c|}
\hline
from & $k_4$ & pool before $B_4$ & $x_1$ & $x_2$ & $x_3$ & $x_4$ & outcome & cost\\\hline
$E$
  & $1$
  & $c'(2){=}2,\ c'(3){=}2,\ c'(4){=}1$
  & $0$ & $1$ & $2$ & $1$
  & $\mathbf{\w(G)=4}$ & $\mathbf{4}$\\\hline
$G$
  & $1$
  & $c'(3)=1,\ c'(4)=1$
  & \multicolumn{4}{c|}{\emph{pruned}}
  & --- & ---\\\hline
\end{tabular}
\end{table}

{
\paragraph{The optimal solution.}
Let watcher $a$ be located at $I_1$, watcher $b$ at $I_2$, watcher $c$ at
$I_3$, and watcher $d$ at $I_4$.

One possible assignment of labels is
$v_1\mapsto\{a\},$
$I_1\mapsto\{a,b\},$
$v_2\mapsto\{b\},$
$I_2\mapsto\{a,c\},$
$v_4\mapsto\{a,b,c\},$
$v_3\mapsto\{b,c\},$
$I_3\mapsto\{b,d\},$
$I_4\mapsto\{c,d\},$
$v_5\mapsto\{c\},$
$v_6\mapsto\{d\}.$

The corresponding watching zones are
$Z_a=\{v_1,I_1,I_2,v_4\},$
$Z_b=\{I_1,v_2,v_3,v_4,I_3\},$
$Z_c=\{I_2,v_3,v_4,I_4,v_5\} $
and
$Z_d=\{I_3,I_4,v_6\}.$
Each zone is contained in the closed neighborhood of the corresponding watcher
location, and the ten labels are nonempty and pairwise distinct. Hence these four watchers form a watching system.
Since three watchers can induce at most $2^3-1=7$
distinct nonempty labels, whereas $N=10$,
we conclude that $\w(G)=4$.}

 \section{A fast  algorithm for the one-clique case}
\label{sec:oneclique}

In this section we assume that all anchors $I_1,\dots,I_n$ share a common point
$x$ and design  an almost-linear time algorithm for this case.

By Corollary~\ref{cor-feasability}, $\w(G)$ is the minimum
of $\sum_t k_t$ over all feasible multiplicity vectors $\bk=(k_1, \ldots, k_n)$. 
We 
denote by $\ktot$  the total number of watchers and by $\ktot_j$ (called prefix sum)  the
number of watchers located at $I_1,\dots,I_j$; formally, $\ktot_0=0$ and, for $j=1,\ldots,n$
\[
 \ktot_j=k_1+\dots+k_j.
\]
In particular,  $\ktot_n=\sum_{t=1}^nk_t=\ktot$.

Every watching system with $\ktot$ watchers yields at most
$2^{\ktot}-1$ nonempty labels. Since the $N$ vertices must receive distinct
nonempty labels,
\begin{equation}\label{(i)}
\ktot\ge \lceil\log_2(N+1)\rceil.
\end{equation}



The algorithm tests candidate values for $\ktot$ in increasing order. For each
candidate, it decides feasibility.
 We start by stating some structural facts and the Hall characterization needed by the
algorithm.

\newcommand{\prefc}{\operatorname{pre}}
\newcommand{\suffc}{\operatorname{suf}}

\begin{table}[t]
\centering
\small
\renewcommand{\arraystretch}{1.15}
\begin{tabular}{p{0.20\textwidth} p{0.72\textwidth}}
\hline
\textbf{Notation} & \textbf{Meaning} \\
\hline

$x$
& A point contained in all anchors. \\

$\ktot$
& Total number of watchers: $\ktot=k_1+\cdots+k_n$. \\

$\ktot_j$
& Number of watchers located at $I_1,\dots,I_j$:
$\ktot_j=k_1+\cdots+k_j$.\\

$\prefc(j)$
& Number of vertices $v$ with $l(v)=1$ and $r(v)\le j$ (prefix supports, and for
$j=n$ also whole-range supports); $\prefc(0)=0$. \\

$\suffc(l)$
& Number of vertices $v$ with $l(v)\ge l$, for $l\ge2$ (suffix supports);
$\suffc(n+1)=0$. \\

$F(\mu,\nu)$
& $2^\nu+2^{\ktot-\mu}-2^{\nu-\mu}$, for $0\le\mu\le\nu\le \ktot$. 
\\


\hline
\end{tabular}
\caption{Notation used in the one-clique case.}
\label{tab:notation-oneclique}
\end{table}

\begin{lemma}\label{lem:types}
Every support is of one of the following three types: A \emph{prefix support} $[1,j]$
with $j<n$, a \emph{suffix support} $[l,n]$ with $l\ge2$, or the \emph{whole range support}
$[1,n]$.
\end{lemma}

\begin{proof}
First of all, we recall that by Lemma~\ref{lem:supports}, the support of any vertex is a nonempty
interval of indices.

Consider a vertex $v=[x',y']$ and an anchor $I_t=[a_t,b_t]$. Since we know that  $x\in I_t$ for each  $t$, we have that 
$a_t\le x\le b_t$. 
Moreover, $I_t\in N[v]$ if and only if $a_t\le y'$ and
$b_t\ge x'$.

If $y'<x$, then $b_t\ge x>y'\ge x'$ for every $t$, so $I_t\in N[v]$ if and only
if $a_t\le y'$. Since $a_t$ is nondecreasing, the support of $v$ is $[1,j]$ for some $j$, giving a prefix support if $j<n$ and the whole range support if $j=n$. If $x'>x$, then
$a_t\le x<x'\le y'$ for every $t$, so $I_t\in N[v]$ if and only if $b_t\ge x'$;
since $b_t$ is nondecreasing, the support of $v$ is $[l,n]$ for some $l$, giving a suffix support if
$l\ge2$ and the whole range support if $l=1$. Finally, if $x'\le x\le y'$, then
$a_t\le x\le y'$ and $b_t\ge x\ge x'$ for every $t$, so $v$ intersects every anchor
and its support is the whole range.
\end{proof}

For $0\le j\le n$, let
\begin{equation}\label{pref}
\prefc(j)=|\{\,v\in V:\ l(v)=1,\ r(v)\le j\,\}|
\end{equation}
denote the number of vertices whose support is
$[1,j']$ for some $j'\le j$.
In particular, $\prefc(n)$ includes the vertices
with whole-range support, and $\prefc(0)=0$.
 \\
 For
$2\le l\le n+1$, let
\begin{equation}\label{suff}
\suffc(l)=|\{\,v\in V:\ l(v)\ge l\,\}|
\end{equation}
denote the number of vertices with a suffix support $[l',n]$,  for some $l'\ge l$; thus
$\suffc(n+1)=0$. The function $\prefc$ is nondecreasing and $\suffc$ is
nonincreasing, and both can be computed from the supports in time $O(N)$. In terms of the batches defined earlier, Lemma~\ref{lem:types} implies that,
for every $j<n$, the batch $B_j$ consists exactly of the vertices with support
$[1,j]$, while $B_n$ consists exactly of the vertices with suffix support or
whole-range support. In particular,
\begin{equation*} 
\prefc(j)=|B_1|+\dots+|B_j|
\ (0\le j<n) \quad \text{and}  \quad \suffc(l)=|\{\,v\in B_n:l(v)\ge l\,\}|
\ (2\le l\le n+1).
\end{equation*}

Next, for integers $0\le\mu\le\nu\le \ktot$ we
define
\begin{equation}\label{F}
F(\mu,\nu)=2^\nu+2^{\ktot-\mu}-2^{\nu-\mu}.
\end{equation}
In the proof of Lemma~\ref{lem:hall1} we show that,
for $2\le l\le j\le n$,
$F(\ktot_{l-1},\ktot_j)-1$ is exactly the number
of labels with $e(\lbl)\le j$ or $s(\lbl)\ge l$.


\begin{lemma}\label{lem:hall1}
A multiplicity vector $\bk$ is feasible if and only if the following three conditions hold:
\begin{enumerate}[label=(\roman*)]
\item Prefix inequalities: \ $\ktot_j\ge\lceil\log_2(\prefc(j)+1)\rceil$
for every $1\le j\le n$;
\item Suffix inequalities: \ 
$\ktot_{l-1}\le
\ktot-\lceil\log_2(\suffc(l)+1)\rceil$
for every $2\le l\le n+1$;
\item Mixed inequalities: \ $F(\ktot_{l-1},\ktot_j)-1\ge \prefc(j)+\suffc(l)$ for every $2\le l\le j\le n$.
\end{enumerate}
\end{lemma}

\begin{proof}
By Lemma~\ref{lem:matching}, we know that $\bk$ is feasible if and only if the bipartite graph with parts  $V$ and  the set of the nonempty $2^\ktot-1$ labels, and where
 $v\in V$ is adjacent to all the labels it can use, has a matching saturating
$V$. By Hall's Theorem  this holds if and only if $|N(X)|\ge|X|$ for every
$X\subseteq V$, where $N(X)$ is the set of labels usable by the vertices in $X$.

\smallskip\noindent
 By Lemma~\ref{lem:matching} and Lemma~\ref{lem:types}:
a vertex with prefix support $[1,j']$ can use exactly the labels with
$e(\lbl)\le j'$, because $l(v)=1\le s(\lbl)$; a vertex with suffix support
$[l',n]$ can use exactly the labels with $s(\lbl)\ge l'$, because
$e(\lbl)\le n$; a vertex with whole range support can use every label.
For $0\le j\le n$ and $2\le l\le n+1$, let
$\mathcal E_j=\{\lbl:e(\lbl)\le j\}$ and $\mathcal B_l=\{\lbl:s(\lbl)\ge l\}$.
A label of $\mathcal E_j$ is a nonempty set of watchers located at
$I_1,\dots,I_j$, so $|\mathcal E_j|=2^{\ktot_j}-1$. Likewise, a label of
$\mathcal B_l$ is a nonempty set of watchers located at $I_l,\dots,I_n$, so
$|\mathcal B_l|=2^{\ktot-\ktot_{l-1}}-1$. \footnote[3]{Both the values $|\mathcal E_j|$ and $|\mathcal B_l|$ are also obtained by summing
$C(s,e,\bk)$ from Lemma~\ref{lem:numlabels}.} If $l\le j$, a label of
$\mathcal E_j\cap\mathcal B_l$ is a nonempty set of watchers located at
$I_l,\dots,I_j$, so $|\mathcal E_j\cap\mathcal B_l|=2^{\ktot_j-\ktot_{l-1}}-1$; if
$l>j$ then $\mathcal E_j\cap\mathcal B_l=\emptyset$, because $s(\lbl)\le e(\lbl)$. Consequently,
for $l\le j$,
\[
|\mathcal E_j\cup\mathcal B_l|
=(2^{\ktot_j}-1)+(2^{\ktot-\ktot_{l-1}}-1)-(2^{\ktot_j-\ktot_{l-1}}-1)=F(\ktot_{l-1},\ktot_j)-1 .
\]

\noindent
\emph{Sufficiency.}
Assume (i)--(iii).
If $n\ge2$, condition~(iii) with $l=2$ and $j=n$
gives
\[
2^\ktot-1
\ge \prefc(n)+\suffc(2)=N.
\]
If $n=1$, the same inequality follows from
condition~(i), since $\prefc(1)=N$.
Now let $X\subseteq V$.
We will show that $|N(X)|\ge |X|$. If $X$ contains a
vertex with whole-range support, then $N(X)$ is the set of all labels and
$|N(X)|=2^\ktot-1\ge N\ge|X|$. Otherwise, let $j$ be the largest right end of
the prefix supports of vertices of $X$ ($j=0$ if there is none) and let $l$ be
the smallest left end of the suffix supports of vertices of $X$ ($l=n+1$ if there is none). We have $$|X|\le\prefc(j)+\suffc(l).$$
Furthermore, since a vertex with support $[1,j']$ has neighborhood $\mathcal E_{j'}$, and
$$
\mathcal E_{j'}\subseteq \mathcal E_{j''}
\qquad\text{whenever } j'\le j'',
$$
and since $j$ is the largest right endpoint among the prefix supports of vertices in $X$, then the union of the neighborhoods of all vertices of $X$, whose support is prefix, is exactly $\mathcal E_j$.
\\
Similarly, since a vertex with support $[l',n]$ has neighborhood $\mathcal B_{l'}$, and
$$
\mathcal B_{l''}\subseteq \mathcal B_{l'}
\qquad\text{whenever } l'\le l'',
$$
and since $l$ is the smallest left endpoint among the suffix supports of vertices in $X$, then the union of the neighborhoods of all vertices of $X$ whose support is a suffix is exactly $\mathcal B_l$.
\\
Therefore,
\[
N(X)=\mathcal E_j\cup\mathcal B_l.
\]
Thus, if $l\le j$, then $2\le l\le j\le n$ and
(iii) gives $|X|\le  \prefc(j)+\suffc(l)  \le F(\ktot_{l-1},\ktot_j)-1=|N(X)|$. If $l>j$, then $\mathcal E_j\cap\mathcal B_l =\emptyset$  and $|N(X)|=(2^{\ktot_j}-1)+(2^{\ktot-\ktot_{l-1}}-1)$; by (i) and
(ii), $2^{\ktot_j}-1\ge\prefc(j)$ and $2^{\ktot-\ktot_{l-1}}-1\ge\suffc(l)$ (both sides
vanish when $j=0$, respectively $l=n+1$), so $|N(X)|\ge|X|$.

\noindent
\emph{Necessity.} 
Let
$X_{l,j}$ be the set of the vertices with $l(v)=1$ and $r(v)\le j$ together with
those with $l(v)\ge l$. Then $|X_{l,j}|=\prefc(j)+\suffc(l)$ and
$N(X_{l,j})\subseteq\mathcal E_j\cup\mathcal B_l$. 
Hence, by Hall's theorem,
$$\prefc(j)+\suffc(l)
=|X_{l,j}|
\le |N(X_{l,j})|
\le |\mathcal E_j\cup\mathcal B_l|
=F(\ktot_{l-1},\ktot_j)-1,$$
which is condition~(iii).
\\
To obtain condition~(i), for $1\le j\le n$ consider
$$
P_j=\{v\in V:l(v)=1,\ r(v)\le j\}.$$
We have $|P_j|=\prefc(j)$ and $N(P_j)\subseteq\mathcal E_j.$  Therefore,
Hall's theorem gives
$$
\prefc(j)
=|P_j|
\le |N(P_j)|
\le |\mathcal E_j|
=2^{\ktot_j}-1.$$
Thus
$\ktot_j\ge\log_2(\prefc(j)+1)$,
and, since $\ktot_j$ is an integer, condition~(i) follows.
\\
Similarly, for $2\le l\le n+1$, let
$$
S_l=\{v\in V:l(v)\ge l\}.
$$
Then $|S_l|=\suffc(l)$ and $N(S_l)\subseteq\mathcal B_l$. Hence Hall's theorem gives
$$\suffc(l)
=|S_l|
\le |N(S_l)|
\le |\mathcal B_l|
=2^{\ktot-\ktot_{l-1}}-1.
$$
Therefore $\ktot-\ktot_{l-1}
\ge\log_2(\suffc(l)+1),
$
which, by integrality, is equivalent to condition~(ii).
\end{proof}

\begin{lemma}\label{lem:monF}
The function $F$ is nondecreasing in $\nu$ and nonincreasing in $\mu$. Specifically,
$F(\mu',\nu')\le F(\mu,\nu)$ whenever $0\le\mu\le\mu'\le\nu'\le\nu\le \ktot$.
\end{lemma}
\begin{proof}
For $\mu\le\nu<\ktot$ we have $F(\mu,\nu+1)-F(\mu,\nu)=2^{\nu}-2^{\nu-\mu}\ge0$, and
for $\mu+1\le\nu\le \ktot$ we have
$F(\mu,\nu)-F(\mu+1,\nu)=2^{\ktot-\mu-1}-2^{\nu-\mu-1}\ge0$, since $\nu\le \ktot$. 
Let $0\le\mu\le\mu'\le\nu'\le\nu\le \ktot$.
Start from $F(\mu',\nu')$ and first decrease the first coordinate from
$\mu'$ to $\mu$ keeping $\nu'$ fixed, and then increase the second coordinate from $\nu'$ to
$\nu$ keeping $\mu$ fixed.
By the inequalities above, neither operation can decrease $F$. Thus, 
$F(\mu',\nu')\le F(\mu,\nu)$.
\end{proof}



\subsection{The mixed inequalities as an upper envelope of lines}

We now show that the mixed  inequalities given in (iii) of Lemma \ref{lem:hall1} can be handled using  the standard correspondence between upper envelopes of lines and planar convex hulls, together with the monotone convex-hull scan; see \cite[Sections~1.1 and~8.2]{deBergEtAl2008}.

Given  a finite family of lines in the plane
$\mathcal L=\{\ell_i(z)=m_i z+b_i\}$,
its \emph{upper envelope} is the
function
\[
U(z)=\max_{\ell_i\in\mathcal L}\ell_i(z).
\]
Thus an upper-envelope query at an abscissa $z$ asks for the maximum value
attained at $z$ by the lines in $\mathcal L$.  A standard algorithmic technique
for maintaining such maxima when new lines are progressively added to $\mathcal L$ is usually called the
\emph{convex-hull trick} ~\cite{deBergEtAl2008}.
We use the monotone version of the convex-hull trick, where 
 the lines are inserted in monotone
order of slope and the query abscissae are also processed in monotone order.

\paragraph{The upper envelope.}
We now reformulate the mixed  inequalities given in (iii) of Lemma \ref{lem:hall1} in terms of the upper envelope of a family of lines.

We first note that the mixed inequalities (iii) for $l \ge 2$ and $j=n$ are already satisfied since $2^\ktot\ge N+1$ holds by \eqref{(i)}.
Indeed,  since $\ktot_n=\ktot$, we have
$F(\ktot_{l-1},\ktot)=2^{\ktot}$.
Furthermore, $\prefc(n)+\suffc(l)\le N$.
Hence,
\[
F(\ktot_{l-1},\ktot)=2^{\ktot} \ge N+1 \ge \prefc(n)+\suffc(l)+1.
\]
Thus, condition~\textup{(iii)} holds for every
pair $(l,n)$.

Fix $\ktot$ and a pair $(l,j)$ with $2\le l\le j<n$. 
The mixed inequality (iii) can be written as 
\begin{equation}\label{eq:mixed-original}
2^{\ktot_j}+2^{\ktot-\ktot_{l-1}}-2^{\ktot_j-\ktot_{l-1}}\ge \prefc(j)+\suffc(l)+1.
\end{equation}
If $\ktot_{l-1}=0$, then the left-hand side equals $2^\ktot$, independently of $\ktot_j$; hence, by \eqref{(i)}, the inequality immediately follows.  Assume therefore
that $\ktot_{l-1}\ge1$.  Multiplying \eqref{eq:mixed-original} by $2^{\ktot_{l-1}}$ gives
\begin{equation}\label{eq:mixed-original1}
(2^{\ktot_{l-1}}-1)2^{\ktot_j}\ge 2^{\ktot_{l-1}}(\prefc(j)+\suffc(l)+1)-2^\ktot.
\end{equation}
For an index $l$ with $\ktot_{l-1}\ge1$, define the line
\begin{equation}\label{eq:lineRl}
R_l(z)=
\frac{2^{\ktot_{l-1}}}{2^{\ktot_{l-1}}-1}\,z
+
\frac{2^{\ktot_{l-1}}(\suffc(l)+1)-2^\ktot}{2^{\ktot_{l-1}}-1}.
\end{equation}
Then \eqref{eq:mixed-original1} is equivalent to
\begin{equation}\label{eq:mixed-line}
2^{\ktot_j}\ge R_l(\prefc(j)).
\end{equation}
Hence, for each fixed $j<n$, to satisfy all the
mixed inequalities with $2\le l\le j$, we must have
\begin{equation}\label{max}
2^{\kappa_j}\ge
\max_{2\le l\le j,\ \kappa_{l-1}>0}
R_l(\operatorname{pre}(j)).
\end{equation}
To this aim, let
\begin{equation}\label{hj}
h_j=\max\{R_l(\prefc(j)):2\le l\le j,\ \ktot_{l-1}>0\},
\end{equation}
where the maximum over the empty set is $-\infty$, and 
for $h\in\mathbb R\cup\{-\infty\}$, define
$$
\Lambda_\ktot(h)=\min\left\{\ktot+1,\left\lceil\log_2\max\{1,h\}\right\rceil\right\}.
$$
\begin{lemma}\label{lem:line-envelope}
Suppose that $2^\ktot\ge N+1$.
Let $1\le j<n$, and suppose that
$0=\ktot_0\le\ktot_1\le\cdots
\le\ktot_{j-1}\le\ktot$
are already fixed.
Then an integer value $\ktot_j\in[0,\ktot]$
extends these prefix sums and satisfies all the mixed
inequalities (iii) of Lemma~\ref{lem:hall1}
with right endpoint $j$ if and only if
\[
\ktot_j\ge
\max\{\ktot_{j-1},\Lambda_\ktot(h_j)\}.
\]
\end{lemma}
\begin{proof}
For every $l$ with $\ktot_{l-1}=0$, the corresponding mixed inequality is immediate,
as observed above.  For $\ktot_{l-1}>0$, by \eqref{max} and
\eqref{hj} we have that satisfying all these mixed inequalities is therefore
equivalent to $2^{\ktot_j}\ge h_j$, which,
for an integer prefix sum $\ktot_j$, is equivalent to
$\ktot_j\ge\Lambda_\ktot(h_j).$  In addition, in order for $\ktot_j$ to extend the previously fixed prefix
sums, we must have $\ktot_j\ge\ktot_{j-1}$. Combining the two requirements gives 
$
\ktot_j\ge
\max\{\ktot_{j-1},\Lambda_\ktot(h_j)\}.
$
\end{proof}

\medskip

The lines $R_l$ (see \eqref{eq:lineRl}) have monotonicity properties allowing the use of 
a standard monotone convex-hull trick. Indeed, the slope of $R_l$ is
$$
\frac{2^{\ktot_{l-1}}}{2^{\ktot_{l-1}}-1}.
$$
For fixed $\ktot$, the prefix sums are considered in the order
$\ktot_0,\ktot_1,\ldots,\ktot_n=\ktot$. Since the prefix sums are nondecreasing, for
every $l$ with $\ktot_{l-1}>0$ we have
$$\frac{2^{\ktot_{l-1}}}{2^{\ktot_{l-1}}-1}
\ge
\frac{2^{\ktot_l}}{2^{\ktot_l}-1}.
$$
Thus, as the prefix sums are determined from left to right, the lines $R_2,R_3,R_4,\ldots$ become available in this order and are inserted into the upper hull in nonincreasing order of slope.

  Moreover, the query points $\prefc(j)$ are non-decreasing in
$j$.
Therefore, these two monotonicity properties allow us to maintain the upper envelope in a stack and to compute efficiently the value $h_j$ as in \eqref{hj}, while  removing  lines that can never be maximal.

\begin{lemma}\label{lem:monotone-hull}
During a left-to-right sweep, the values
$$h_j=\max\{R_l(\prefc(j)):2\le l\le j,\ \ktot_{l-1}>0\}$$
can be maintained in total $O(n)$ time.
\end{lemma}
\begin{proof}
Ignore indices $l$ for which $\ktot_{l-1}=0$.  When the index $l$ is reached, the line
$R_l$ is known because $\ktot_{l-1}$ has already been fixed (recall \eqref{eq:lineRl}).  The
slopes of the inserted lines are nonincreasing, while the query abscissae
$\prefc(j)$ are nondecreasing. 

Consider first equal slopes.  If two indices $l<l'$ have
$\ktot_{l-1}=\ktot_{l'-1}$, then $\suffc(l)\ge\suffc(l')$, and hence the intercept of
$R_l$ is at least that of $R_{l'}$.  Therefore, $R_{l}(z) \ge R_{l'}(z)$ for each $z$, 
and then $R_{l'}$ can simply be discarded. 
Since equal slopes occur consecutively, it is
sufficient to remember the slope of the last
incoming line and discard every subsequent line
having the same slope.
After discarding these lines, the remaining lines
arrive in strictly decreasing order of slope.

We can  maintain these lines in a stack.
For two lines $R_l,R_{l'}$ of distinct slopes, let
$q(R_l,R_{l'})$ denote the abscissa of their intersection.
The stack maintains the following invariant: if 
$R_{l_1},\ldots,R_{l_p}$, with $l_1<\cdots<l_p$, are the lines currently retained in the stack, in decreasing slope order, then
\begin{equation}
    \label{invar}
q(R_{l_1},R_{l_2})>q(R_{l_2},R_{l_3})>\cdots>q(R_{l_{p-1}},R_{l_p}).
\end{equation}
Consider the top two lines of the stack \(R_{l_{p-1}}\) and \(R_{l_p}\), and suppose that  a new
line $R_{j}$ is inserted.  The  slopes satisfy
$m_{l_{p-1}}>m_{l_{p}}>m_{j}$.
Since $m_{l_{p-1}}>m_{l_p}$, the line $R_{l_p}$ lies above $R_{l_{p-1}}$ exactly to the left of
$q(R_{l_{p-1}},R_{l_p})$. Similarly, since $m_{l_p}>m_{j}$, the line $R_{l_p}$ lies above
$R_{j}$ exactly to the right of $q(R_{l_p},R_{j})$. Therefore, $R_{l_p}$ can be strictly above
both other lines only if there exists an
abscissa $z$ such that
$
q(R_{l_p},R_{j})<z<q(R_{l_{p-1}},R_{l_p}).
$
This happens if and only if
$$q(R_{l_p},R_{j})<q(R_{l_{p-1}},R_{l_p}).$$
Therefore, if
$
q(R_{l_p},R_{j})\ge q(R_{l_{p-1}},R_{l_p}),
$
then $R_{l_p}$ is never strictly above both
$R_{l_{p-1}}$ and $R_j$ and can be removed
without changing their upper envelope.

Thus the stack stores exactly those lines that may still appear on the upper envelope, with their intersection abscissae ordered according to the invariant (\ref{invar}).

We now describe how to process a query to the upper hull at abscissa $z=\prefc(j)$.
While the stack contains at least two lines and
$$
R_{l_{p-1}}(z)\ge R_{l_p}(z),
$$
we remove the top line $R_{l_p}$ of the stack.
Since the query abscissae
$\prefc(j)$ are nondecreasing in $j$, every subsequent query is performed
at some abscissa $z'\ge z$. Moreover, since $R_{l_{p-1}}$ has larger slope
than $R_{l_p}$, we have
$$R_{l_{p-1}}(z')\ge R_{l_p}(z')
\qquad\text{for every }z'\ge z.
$$
Hence $R_{l_p}$ is no longer needed to compute
the maximum at any subsequent query point
and may be removed.
Furthermore, after removing $R_{l_{p}}$, the invariant already holds since $q(R_{l_1},R_{l_2})>q(R_{l_2},R_{l_3})>\cdots>q(R_{l_{p-2}},R_{l_{p-1}})$.

Hence, for each query $z$ the stack is scanned by the back removing the last line until either one line remains or 
 $p\ge2$, and
$$
R_{l_{p-1}}(z)<R_{l_{p}}(z),
\qquad\text{equivalently}\qquad
z<q(R_{l_{p-1}},R_{l_{p}}).
$$
The invariant then gives
$$z<q(R_{l_i},R_{l_{i+1}})
\qquad\text{for every }i<p,
$$
and hence
$$
R_{l_1}(z)<R_{l_2}(z)<\cdots<R_{l_p}(z).
$$
Thus the last retained line attains the maximum. If the stack contains a single line (i.e., $p=1$) the conclusion is immediate. If the stack is empty, the query  returns $-\infty$.

Since the query abscissae are nondecreasing,
removing a line during a query does not affect
the maximum at any subsequent query point. Together with the correctness of the insertion deletions proved above, this shows that every query returns the required value $h_j$.

Both the number of  incoming lines and the number of queries are upper bounded by $n$.
Moreover, each retained line is pushed once and popped at most once.
Thus the total number of operations is $O(n)$.
\end{proof}

\subsection{The greedy sweep algorithm}

Given a candidate $\ktot$, the algorithm proceeds as follows.\\
Initially set  $\widehat \ktot_0=0$ and create an empty upper hull.\\
For $j=1,\ldots,n-1$,  insert the line corresponding to $l=j$ whenever
$j\ge2$ and $\widehat \ktot_{j-1}>0$.  \\
Query the upper hull at $\prefc(j)$ and let $h_j$
be the returned value.  \\
Set
\begin{equation}\label{eq:fast-greedy}
\widehat \ktot_j=
\max\bigl\{\widehat \ktot_{j-1},\ \left\lceil\log_2(\prefc(j)+1)\right\rceil,\ \Lambda_\ktot(h_j)\bigr\}.
\end{equation}
If $\widehat \ktot_j>\ktot-\left\lceil\log_2(\suffc(j+1)+1)\right\rceil$, reject $\ktot$. \\
If no rejection occurs, set
$\widehat \ktot_n=\ktot$ and recover
\[
 k_1=\widehat \ktot_1,\qquad
 k_j=\widehat \ktot_j-\widehat \ktot_{j-1}\quad(2\le j\le n).
\]

The next lemma proves the key correctness invariant. 

\begin{lemma}\label{lem:fast-greedy-minimal}
Fix $\ktot$ satisfying $2^\ktot\ge N+1$.  Let
$\ktot_0^*,\ktot_1^*,\ldots,\ktot_n^*$ be the prefix sums of any feasible multiplicity
vector of total size $\ktot$.  For every index $j$ reached by the greedy sweep,
the value $\widehat\ktot_j$ computed before
the rejection test satisfies
\[
\widehat\ktot_j\le\ktot_j^*.
\]
\end{lemma}

\begin{proof}
We argue by induction on $j$.  The case $j=0$ is immediate.  Assume the claim
holds up to $j-1$.  
To prove $\widehat \ktot_j\le \ktot_j^*$, 
we show that each of the three quantities in~\eqref{eq:fast-greedy} is at most $\kappa_j^*$.

First, since the prefix sums $\ktot_0^*,\ktot_1^*,\ldots,\ktot_n^*$ are nondecreasing we have 
$$\widehat \ktot_{j-1}\le \ktot_{j-1}^*\le \ktot_j^*.$$
Moreover, condition~\textup{(i)} of Lemma~\ref{lem:hall1} gives $$\ktot_j^* \ge \left\lceil\log_2(\prefc(j)+1)\right\rceil.$$
Finally, it remains to prove that $\ktot_j^* \ge \Lambda_\ktot(h_j)$.
 Fix $2\le l\le j$ such that $\widehat \ktot_{l-1} >0$.  By the
induction hypothesis, $\widehat \ktot_{l-1}\le \ktot_{l-1}^*$.  
Since $F$ is nonincreasing in its first argument
by Lemma~\ref{lem:monF}, and since the feasible vector $\ktot^*$ satisfies 
 (iii) of Lemma \ref{lem:hall1}, we have
$$F(\widehat\ktot_{l-1},\ktot_j^*)
\ge
F(\ktot^*_{l-1},\ktot_j^*)
\ge
\prefc(j)+\suffc(l)+1.
$$
Since $\widehat \ktot_{l-1} >0$ the same derivation leading to  \eqref{eq:mixed-line} applies, and hence
$2^{\ktot_j^*}\ge R_l(\prefc(j))$. Since this holds for every $l\in\{2,\ldots,j\}$
with $\widehat\ktot_{l-1}>0$, it follows that  $2^{\ktot_j^*}\ge h_j$, and therefore
\begin{equation}\label{k*j}
\ktot_j^* \ge  \Lambda_\ktot(h_j).
\end{equation}
\end{proof}

\begin{theorem}\label{thm:greedy-oneclique-test}
Fix $\ktot$ such that  $2^\ktot\ge N+1$.  The greedy sweep algorithm accepts $\ktot$ if and
only if there exists a feasible multiplicity vector with total size $\ktot$. In particular, if 
the greedy sweep algorithm accepts, then the vector $\bk$ reconstructed from the prefix sums
$\widehat \ktot_j$ is feasible.
\end{theorem}

\begin{proof}
Suppose first that there exists a feasible
multiplicity vector of total size $\ktot$,
with prefix sums $\ktot_j^*$.
By Lemma~\ref{lem:fast-greedy-minimal}, for every
index $j$ reached by the greedy sweep we have
$\widehat\ktot_j\le\ktot_j^*$.
If we apply \textup{(ii)} of
Lemma~\ref{lem:hall1}  with  $l=j+1$, we get  
$$\ktot_j^*\le \ktot-\left\lceil\log_2(\suffc(j+1)+1)\right\rceil.$$  
This implies that 
$\widehat \ktot_j\le \ktot-\left\lceil\log_2(\suffc(j+1)+1)\right\rceil$.
Therefore,  the sweep never rejects.

\medskip

Suppose now that the sweep terminates without rejection.  By
construction, we know that 
$$0=\widehat \ktot_0\le\widehat \ktot_1\le\cdots\le\widehat \ktot_{n-1}\le \ktot.$$ 
We have now that all the conditions of Lemma~\ref{lem:hall1} involving indices $j<n$ are satisfied by the prefix sums $\widehat\kappa_0,\ldots,\widehat\kappa_n$. Indeed,\\
-- equation~\eqref{eq:fast-greedy} enforces condition~\textup{(i)}
for every $j<n$, \\
-- Lemma~\ref{lem:line-envelope} enforces all mixed inequalities~\textup{(iii)} 
with right endpoint $j<n$, and \\
-- the tests $\widehat \ktot_j\le \ktot-\left\lceil\log_2(\suffc(j+1)+1)\right\rceil$ enforce
condition~\textup{(ii)}, for  $l=2,\ldots,n$.
\\
It remains only to consider $j=n$.  Condition~\textup{(i)} at $j=n$ is
immediate because $\prefc(n)\le N$ and $2^\ktot\ge N+1$.  Moreover
\[
F(\widehat \ktot_{l-1},\ktot)=2^\ktot
\]
for any $l$, while the prefix class counted by $\prefc(n)$ and the suffix
class counted by $\suffc(l)$ are disjoint for $l\ge2$. Therefore, we get
\[
\prefc(n)+\suffc(l)+1\le N+1\le2^\ktot.
\]
Hence, all mixed inequalities with $j=n$ are
immediate, as is condition~(ii) for $l=n+1$.
Therefore, all three conditions of
Lemma~\ref{lem:hall1} hold, and $\bk$ is feasible.
\end{proof}

\begin{algorithm}[t!]
\caption{One-clique case: the greedy sweep algorithm}
\label{alg:oneclique-greedy}
\KwIn{The arrays $\prefc(1),\ldots,\prefc(n)$ and
$\suffc(2),\ldots,\suffc(n+1)$, and a candidate total size $\ktot$ satisfying $2^\ktot\ge N+1$.}
\KwOut{A feasible multiplicity vector of total size $\ktot$, or \textsc{reject}.}

$\widehat \ktot_0\gets0$; initialize an empty monotone upper hull $\mathcal H$\;

\For{$j\gets1$ \KwTo $n-1$}{
    \If{$j\ge2$ \textbf{and} $\widehat \ktot_{j-1}>0$}{
      insert in $\mathcal H$ the line $R_j$ of \eqref{eq:lineRl}, using
$\widehat{\ktot}_{j-1}$ and $\suffc(j)$\;
    }
    $h\gets\mathcal H.\mathrm{query}(\prefc(j))$ 
    (take $h=-\infty$ if $\mathcal H$ is empty)\;
    $\widehat \ktot_j\gets
\max\{\widehat \ktot_{j-1},
      \lceil\log_2(\prefc(j)+1)\rceil,
      \Lambda_{\ktot}(h)\}$\;
    \lIf{$\widehat \ktot_j>\ktot-\lceil\log_2(\suffc(j+1)+1)\rceil$}{\Return \textsc{reject}}
}
$\widehat \ktot_n\gets \ktot$\;
$k_1\gets\widehat \ktot_1$\;
\For{$j\gets2$ \KwTo $n$}{
    $k_j\gets\widehat \ktot_j-\widehat \ktot_{j-1}$\;
}
\Return $\bk$\;
\end{algorithm}



\begin{theorem}\label{thm:oneclique-greedy}
Given an interval representation of a graph $G$
with $N$ vertices in which all anchors share
a common point, $\w(G)$ can be computed in
$O(N\log N)$ time.
\end{theorem}

\begin{proof}
By \eqref{(i)}, we know that $\ktot\ge \lceil\log_2(N+1)\rceil.$
On the other hand, by Lemma~\ref{lem:norm}, we have that there exists  an optimal watching
system in which any watcher is located at an anchor. Since all anchors contain
the common point $x$, if we apply Lemma~\ref{lem:compression}  at $x$, we get
\[
\ktot\le 2\lceil\log_2(\Delta+2)\rceil.
\]
Therefore,  there exists an optimal solution such that
\[
\lceil\log_2(N+1)\rceil\le \ktot\le
2\lceil\log_2(\Delta+2)\rceil.
\]

This implies that it is sufficient  to run Algorithm~\ref{alg:oneclique-greedy} to test $O(\log\Delta)$ candidate values for $\ktot$.  

By Lemma~\ref{lem:monotone-hull}, all line
insertions and envelope queries require $O(n)$
arithmetic operations. Since $\ktot=O(\log N)$,
all rational comparisons can be performed exactly
using integers with $O(\log N)$ bits.

The update in~\eqref{eq:fast-greedy} can be
implemented by starting from
$\max\{\widehat\ktot_{j-1},
\lceil\log_2(\prefc(j)+1)\rceil\}$
and increasing this value until
$2^{\widehat\ktot_j}\ge h_j$ holds or the
suffix bound is violated.
Since the prefix sums are nondecreasing, at most
$O(\ktot)$ increments are performed during the
entire sweep.

Hence, under the standard word-RAM model,
each feasibility test takes $O(n+\ktot)$ time.
Testing all candidate values takes
$O(n\log\Delta+\log^2\Delta)$ time.
By Theorem~\ref{thm:greedy-oneclique-test},
$\w(G)$ is the first accepted value of $\ktot$.

The anchors, supports, and maximum degree can
be computed in $O(N\log N)$ time, while the
arrays $\prefc$ and $\suffc$, together with
their associated logarithmic bounds, can be
computed in $O(N)$ additional time.  Since
$n\le N$ and $\log\Delta\le\log N$, the  desired bound follows.
\end{proof}

\subsection{Example}

\begin{figure}[t]
\centering
\begin{tikzpicture}[x=1.0cm,y=0.55cm]
  \draw[->,gray] (-0.3,0) -- (12.8,0);
  \foreach \x in {0,...,12} {
    \draw[gray] (\x,0.12) -- (\x,-0.12) node[below,font=\scriptsize] {\x};
  }

  \draw[dashed,gray] (6,0) -- (6,11.8);
  \node[font=\small,anchor=south] at (6,11.8) {$x$};

  \draw[line width=2.2pt] (0,6)    -- (6,6)
      node[midway,above,font=\small] {$I_1$};
  \draw[line width=2.2pt] (2,7.5)  -- (8,7.5)
      node[midway,above,font=\small] {$I_2$};
  \draw[line width=2.2pt] (4,9)    -- (10,9)
      node[midway,above,font=\small] {$I_3$};
  \draw[line width=2.2pt] (6,10.5) -- (12,10.5)
      node[midway,above,font=\small] {$I_4$};

  \fill[red] (1.2,6) circle (3.2pt)
      node[below,font=\scriptsize,text=red] {$a$};
  \fill[red] (3.4,7.5) circle (3.2pt)
      node[below,font=\scriptsize,text=red] {$b$};
  \fill[red] (8.5,9) circle (3.2pt)
      node[below,font=\scriptsize,text=red] {$c$};
  \fill[red] (10.5,10.5) circle (3.2pt)
      node[below,font=\scriptsize,text=red] {$d$};

  \node[font=\scriptsize,anchor=west] at (6.1,6)    {$[1,4]$};
  \node[font=\scriptsize,anchor=west] at (8.1,7.5)  {$[1,4]$};
  \node[font=\scriptsize,anchor=west] at (10.1,9)   {$[1,4]$};
  \node[font=\scriptsize,anchor=west] at (12.1,10.5){$[1,4]$};

  \draw[line width=1pt] (0,2) -- (1,2);
  \node[font=\small,anchor=south] at (0.5,2) {$v_{11}$};
  \node[font=\scriptsize,anchor=north] at (0.5,2) {$[1,1]$};

  \draw[line width=1pt] (2,3.4) -- (3,3.4);
  \node[font=\small,anchor=south] at (2.5,3.4) {$v_{12}$};
  \node[font=\scriptsize,anchor=north] at (2.5,3.4) {$[1,2]$};

  \draw[line width=1pt] (4,4.8) -- (5,4.8);
  \node[font=\small,anchor=south] at (4.5,4.8) {$v_{13}$};
  \node[font=\scriptsize,anchor=north] at (4.5,4.8) {$[1,3]$};

  \foreach \xx/\yy/\lab in {
      6.35/1.65/1,
      6.70/2.45/2,
      7.05/1.65/3,
      7.40/2.45/4,
      7.75/1.65/5}
    {
      \fill (\xx,\yy) circle (2pt);
      \node[font=\scriptsize,anchor=south] at (\xx,\yy) {$u_{\lab}$};
    }
  \node[font=\scriptsize,anchor=north] at (7.05,1.45)
      {five vertices with support $[2,4]$};

  \fill (9,3.4) circle (2pt);
  \node[font=\small,anchor=south] at (9,3.4) {$v_{34}$};
  \node[font=\scriptsize,anchor=north] at (9,3.4) {$[3,4]$};

  \draw[line width=1pt] (11,2) -- (12,2);
  \node[font=\small,anchor=south] at (11.5,2) {$v_{44}$};
  \node[font=\scriptsize,anchor=north] at (11.5,2) {$[4,4]$};
\end{tikzpicture}
\caption{A concrete interval representation for the one-clique example. Thick segments are the four
anchors, thin segments and black dots are the remaining vertices, and the small
labels indicate the supports $[l(v),r(v)]$. The dashed line marks the common
point $x=6$. The red dots are the four watchers of the solution
$k=(1,1,1,1)$, one located at each anchor.}
\label{fig:greedy-example-interval-model}
\end{figure}
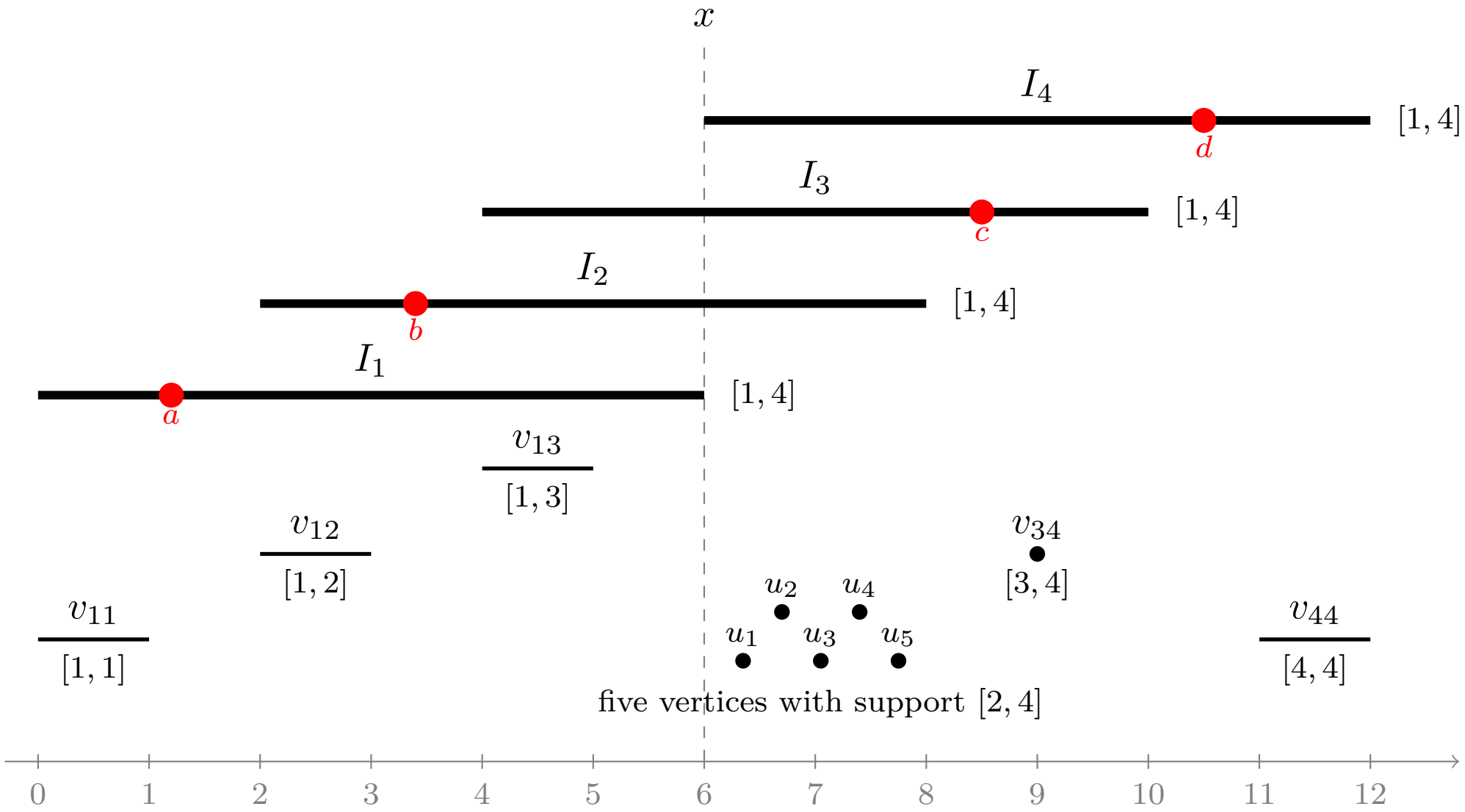

Consider an instance with four anchors $I_1,I_2,I_3,I_4$ sharing a common
point and with the following support multiplicities:
\[
\begin{array}{c|ccccccc}
\text{support} &[1,1]&[1,2]&[1,3]&[1,4]&[2,4]&[3,4]&[4,4]\\ \hline
\text{number of vertices} &1&1&1&4&5&1&1
\end{array}
\]
Thus $n=4$ and $N=14$.  Figure~\ref{fig:greedy-example-interval-model} gives a
concrete interval representation of the same support pattern.

The corresponding counts are
\[
\begin{array}{c|cccc}
 j&1&2&3&4\\ \hline
 \prefc(j)&1&2&3&7
\end{array}
\qquad\text{and}\qquad
\begin{array}{c|cccc}
 l&2&3&4&5\\ \hline
 \suffc(l)&7&2&1&0.
\end{array}
\]
Since $N+1=15$, inequality~\eqref{(i)} rules out
$\ktot\le3$, so we test $\ktot=4$.
The pure prefix and suffix bounds are, respectively,
\[
\left(
\left\lceil\log_2(\prefc(j)+1)\right\rceil
\right)_{j=1}^4
=(1,2,2,3),\]
and
\[
\left(
\ktot-\left\lceil\log_2(\suffc(j+1)+1)\right\rceil
\right)_{j=1}^3
=(1,2,3).
\]

At $j=1$ the hull is empty, so $\widehat \ktot_1=1$.  Before the query for $j=2$
we insert the line corresponding to $l=2$.  Since  we have $\widehat \ktot_1=1$ and
$\suffc(2)=7$,  we get
\[
R_2(z)=\frac{2}{1}z+\frac{2(8)-16}{1}=2z.
\]
At $\prefc(2)=2$ this gives $h_2=4$, so
$\Lambda_4(h_2)=2$ and $\widehat \ktot_2=2$.

Before making the query for $j=3$,  we insert the line for $l=3$.  Now we have 
$ \widehat \ktot_2=2$ and $\suffc(3)=2$ which implies 
\[
R_3(z)=\frac43 z+\frac{4(3)-16}{3}=\frac{4z-4}{3}.
\]
At $\prefc(3)=3$ we have
\[
R_2(3)=6,
\qquad
R_3(3)=\frac83,
\]
and the upper envelope returns $h_3=6$ and
$\Lambda_4(h_3)=3$.  This implies that 
\[
\widehat \ktot_3=
\max\left\{
\widehat \ktot_2,
\left\lceil\log_2(\prefc(3)+1)\right\rceil,
3
\right\}
=3.
\]
Since none of the
upper bounds $\ktot-\left\lceil\log_2(\suffc(j+1)+1)\right\rceil$ is violated, we set $\widehat \ktot_4=4$ and obtain
\[
(k_1, k_2, k_3, k_4)=(1,1,1,1).
\]
Thus we have that $\ktot=4$ is feasible.  Since we know that  $\ktot\le3$ is impossible, 
we conclude that $\w(G)=4.$

\section{Consequences for NP-hardness}

The \emph{Exponential Time Hypothesis}
(ETH)~\cite{IP01} states that there exists
$\delta>0$ such that 3-SAT on $n$ variables
cannot be solved in time $O(2^{\delta n})$.

\begin{fact}\label{cor:eth}
Suppose there is a polynomial-time reduction from 3-SAT to the problem ``given an
interval graph $G$ and an integer $\ktot$, does $\w(G)\le \ktot$ hold?''. Then 3-SAT on formulas with $n$ variables
and no repeated clauses is solvable in time
$2^{O(\log^2 n)}$, and ETH fails. Moreover,
$\mathrm{NP}\subseteq\mathrm{DTIME}\bigl(n^{O(\log n)}\bigr)$.
\end{fact}
\begin{proof}
Let $\varphi$ be a 3-CNF formula on $n$ variables.
Without loss of generality, we assume that
$\varphi$ contains no repeated clauses.
Since there are at most $(2n)^3$ distinct clauses
with three literals, the encoding of $\varphi$
has length $|\varphi|\le n^{c_0}$ for some constant $c_0$.

The reduction would produce, in polynomial time, a pair $(G_\varphi,\ktot_\varphi)$ with
$N\le|\varphi|^{c}$ vertices such that $\varphi$ is satisfiable if and only if
$\w(G_\varphi)\le \ktot_\varphi$. Then $\log N\le c\,c_0\log n=O(\log n)$. An interval representation of $G_\varphi$
can be computed in polynomial time. By
Theorem~\ref{thm:quasipoly}, whether $\w(G_\varphi)\le \ktot_\varphi$ can be decided
in time
\[
N^{O(\log N)}=2^{O(\log^2 N)}=2^{O(\log^2 n)}.
\]
Since $\log^2 n=o(n)$, this yields a
$2^{o(n)}$-time algorithm for 3-SAT,
contradicting ETH.

We prove now  the second claim. Since 3-SAT is NP-complete, every language in NP
admits a polynomial-time reduction to 3-SAT.
Composing the reductions, an instance of size $m$ can be solved by deciding on  
interval graphs of size $m^{O(1)}$, which can be done  in time
$(m^{O(1)})^{O(\log m)}=m^{O(\log m)}$.
\end{proof}
Thus, unless ETH fails, the Watching System
problem on interval graphs cannot be NP-hard
under polynomial-time reductions.
This provides a conditional complexity separation
from the Identifying Code problem, which is
NP-complete on interval graphs~\cite{FMNPV17}.
\end{document}